%% file: paper.tex
\documentclass[resetfootnote,trackchanges, twocolumn, twocolappendix]{aastex7}
\shorttitle{A Census of Globular Clusters in Nearby Late-Type Galaxies}
\shortauthors{P. dos Santos-Lopes, A. L. Chies-Santos \& J. P. Caso et al.}

\begin{document}


\title{J-PLUS: Time Capsules Buried in Neighboring Gardens — I. A Census of Globular Clusters in Nearby Late-Type Galaxies}

\suppressAffiliations

\author[orcid=0009-0005-7299-4168]{Pedro dos Santos-Lopes}
\affiliation{Departamento de Astronomia, Instituto de Física, Universidade Federal do Rio Grande do Sul, Porto Alegre, RS 90040-060, Brazil}
\email[show]{lopes.pedro@ufrgs.br}

\author[0000-0003-3220-0165]{Ana L. Chies-Santos}
\affiliation{Departamento de Astronomia, Instituto de Física, Universidade Federal do Rio Grande do Sul, Porto Alegre, RS 90040-060, Brazil}
\email[show]{ana.chies@ufrgs.br}

\author[0000-0003-0812-9928]{Juan P. Caso}
\affiliation{Facultad de Ciencias Astronómicas y Geofísicas de la Universidad Nacional de La Plata, and Instituto de Astrofísica de La Plata, Paseo del Bosque S/N,B1900FWA La Plata, Argentina}
\affiliation{Consejo Nacional de Investigaciones Científicas y Técnicas, Godoy Cruz 2290, C1425FQB, Ciudad Autónoma de Buenos Aires, Argentina}
\email[show]{jpceda@gmail.com}

\author[0000-0002-4102-1751]{Charles J. Bonatto}
\affiliation{Departamento de Astronomia, Instituto de Física, Universidade Federal do Rio Grande do Sul, Porto Alegre, RS 90040-060, Brazil}
\email{charles.bonatto@ufrgs.br}

\author[orcid=0009-0008-4034-7670]{Pedro Floriano}
\affiliation{Departamento de Astronomia, Instituto de Física, Universidade Federal do Rio Grande do Sul, Porto Alegre, RS 90040-060, Brazil}
\email{pedro.floriano@ufrgs.br}  

\author[orcid=0009-0001-0407-8134,sname=Schweder-Souza]{Nicholas Schweder-Souza}
\affiliation{Departamento Acadêmico de Física, Universidade Tecnológica Federal do Paraná, Av. Sete de Setembro 3165, Curitiba, Brazil}
\email{nicholassouza@alunos.utfpr.edu.br} 

\author[0000-0002-8139-7278]{Thayse A. Pacheco}
\affiliation{Departamento de Astronomia, Instituto de Física, Universidade Federal do Rio Grande do Sul, Porto Alegre, RS 90040-060, Brazil}
\affiliation{Observatoire astronomique de Strasbourg, Université de Strasbourg, 11 rue de l'Université, 67000 Strasbourg, France}
\email{thayse.pacheco@gmail.com}

\author[0000-0001-7207-4584]{Rafael S. de Souza}
\affiliation{Centre for Astrophysics Research, University of Hertfordshire, College Lane, Hatfield, AL10 9AB, UK}
\affiliation{Departamento de Astronomia, Instituto de Física, Universidade Federal do Rio Grande do Sul, Porto Alegre, RS 90040-060, Brazil}
\affiliation{Department of Physics \& Astronomy, University of North Carolina at Chapel Hill, NC 27599-3255, USA}
\email{r.da-silva-de-souza@herts.ac.uk}

\author[0000-0003-3372-3638]{Niranjana P.}
\affiliation{Departamento de Astronomia, Instituto de Física, Universidade Federal do Rio Grande do Sul, Porto Alegre, RS 90040-060, Brazil}
\email{niranjanapbhasri@gmail.com}

\author[0000-0003-1846-4826]{Paula R. T. Coelho}
\affiliation{Universidade de São Paulo, Instituto de Astronomia, Geofísica e Ciências Atmosféricas, 05508-090 São Paulo, Brazil}
\email{pcoelho@usp.br}

\author[0000-0002-9891-8017]{L. A. Guti\'{e}rrez-Soto}
\affiliation{Departamento de Astronomia, Instituto de Física, Universidade Federal do Rio Grande do Sul, Porto Alegre, RS 90040-060, Brazil}
\email{gsoto.angel@gmail.com}

\author[0009-0006-9134-2234]{Gabriel K. de Barbosa}
\affiliation{Departamento de Astronomia, Instituto de Física, Universidade Federal do Rio Grande do Sul, Porto Alegre, RS 90040-060, Brazil}
\email{gkbarbosa29@google.com}

\author{David Martínez-Delgado}
\affiliation{Centro de Estudios de Física del Cosmos de Aragón (CEFCA), 1 Plaza San Juan, 44001 Teruel, Spain}
\affiliation{ARAID Foundation, Avda. de Ranillas, 1D, E-50018 Zaragoza,
Spain}
\affiliation{Unidad Asociada CEFCA–IAA, CEFCA, Unidad Asociada al CSIC por el IAA y el IFCA, Plaza San Juan 1, 44001 Teruel, Spain}
\email{dmartinez@cefca.es}

\author[0000-0002-1261-1015]{Marco A Canossa-Gosteinski}
\affiliation{Kapteyn Astronomical Institute, University of Groningen, Landleven 12, NL-9747 AD Groningen, the Netherlands}
\email{canossa.marco@gmail.com}

\author[0000-0001-6987-1531]{Eduardo Machado-Pereira}
\affiliation{Centro de Estudios de Física del Cosmos de Aragón (CEFCA), 1 Plaza San Juan, 44001 Teruel, Spain}
\affiliation{Departamento de Astronomia, Instituto de Física, Universidade Federal do Rio Grande do Sul, Porto Alegre, RS 90040-060, Brazil}
\email{eduardompereira93@gmail.com}

\author[0009-0009-3088-5886]{Nicole Louise Klock-Miranda}
\affiliation{Departamento de Astronomia, Instituto de Física, Universidade Federal do Rio Grande do Sul, Porto Alegre, RS 90040-060, Brazil}
\email{nicolelouisemiranda@gmail.com}

\author[0009-0009-6648-3555]{Eduardo G. da Silveira}
\affiliation{Departamento de Astronomia, Instituto de Física, Universidade Federal do Rio Grande do Sul, Porto Alegre, RS 90040-060, Brazil}
\email{eduardogodoy028@gmail.com}

\author{C. López-Sanjuan}
\affiliation{Centro de Estudios de Física del Cosmos de Aragón (CEFCA), 1 Plaza San Juan, 44001 Teruel, Spain}
\affiliation{Unidad Asociada CEFCA–IAA, CEFCA, Unidad Asociada al CSIC por el IAA y el IFCA, Plaza San Juan 1, 44001 Teruel, Spain}
\email{clsj@cefca.es}

\author{Yolanda Jiménez Teja}
\affiliation{Instituto de Astrofísica de Andalucía (IAA-CSIC), Glorieta de la Astronomía s/n, 18008 Granada, Spain}
\email{yojite@iaa.csic.es}

\author[0000-0003-2127-2841]{L. Lomelí-Núñez}
\affiliation{Valongo Observatory, Federal University of Rio de Janeiro, Ladeira Pedro Antonio 43, Saude Rio de Janeiro, RJ, 20080-090, Brazil}
\email{luislomeli@ov.ufrj.br}

\author{A. Alvarez-Candal}
\affiliation{Instituto de Astrofísica de Andalucía (IAA-CSIC), Glorieta de la Astronomía s/n, 18008 Granada, Spain}
\email{varobes@gmail.com}

\author{H. Vázquez Ramió}
\affiliation{Centro de Estudios de Física del Cosmos de Aragón (CEFCA), 1 Plaza San Juan, 44001 Teruel, Spain}
\affiliation{Unidad Asociada CEFCA–IAA, CEFCA, Unidad Asociada al CSIC por el IAA y el IFCA, Plaza San Juan 1, 44001 Teruel, Spain}
\email{hvr@cefca.es}

\author{A. J. Cenarro}
\affiliation{Centro de Estudios de Física del Cosmos de Aragón (CEFCA), 1 Plaza San Juan, 44001 Teruel, Spain}
\affiliation{Unidad Asociada CEFCA–IAA, CEFCA, Unidad Asociada al CSIC por el IAA y el IFCA, Plaza San Juan 1, 44001 Teruel, Spain}
\email{cenarro@cefca.es}

\author{A. Marín-Franch}
\affiliation{Centro de Estudios de Física del Cosmos de Aragón (CEFCA), 1 Plaza San Juan, 44001 Teruel, Spain}
\affiliation{Unidad Asociada CEFCA–IAA, CEFCA, Unidad Asociada al CSIC por el IAA y el IFCA, Plaza San Juan 1, 44001 Teruel, Spain}
\email{amarin@cefca.es}

\author{R. E. Angulo}
\affiliation{Donostia International Physics Centre (DIPC), Paseo Manuel de Lardizabal 4, 20018 Donostia-San Sebastián, Spain}
\affiliation{IKERBASQUE, Basque Foundation for Science, 48013, Bilbao, Spain}
\email{reangulo@gmail.com}

\author{A. Ederoclite}
\affiliation{Centro de Estudios de Física del Cosmos de Aragón (CEFCA), 1 Plaza San Juan, 44001 Teruel, Spain}
\email{aederocl.astro@gmail.com}

\author{D. Cristóbal-Hornillos}
\affiliation{Centro de Estudios de Física del Cosmos de Aragón (CEFCA), 1 Plaza San Juan, 44001 Teruel, Spain}
\email{dchornillos@gmail.com}

\author{R. A. Dupke}
\affiliation{Observatório Nacional - MCTI (ON), Rua Gal. José Cristino 77, São Cristóvão, 20921-400 Rio de Janeiro, Brazil}
\affiliation{University of Michigan, Department of Astronomy, 1085 South University Ave., Ann Arbor, MI 48109, USA}
\affiliation{University of Alabama, Department of Physics and Astronomy, Gallalee Hall, Tuscaloosa, AL 35401, USA}
\email{rdupke@gmail.com}

\author{C. Hernández-Monteagudo}
\affiliation{Instituto de Astrofísica de Canarias, La Laguna, 38205, Tenerife, Spain}
\affiliation{Departamento de Astrofísica, Universidad de La Laguna, 38206, Tenerife, Spain}
\email{carloshernandezmonteagudo@gmail.com}

\author{M. Moles}
\affiliation{Centro de Estudios de Física del Cosmos de Aragón (CEFCA), 1 Plaza San Juan, 44001 Teruel, Spain}
\email{moles@cefca.es}

\author{L. Sodré Jr.}
\affiliation{Universidade de São Paulo, Instituto de Astronomia, Geofísica e Ciências Atmosféricas, 05508-090 São Paulo, Brazil}
\email{laerte.sodre@iag.usp.br}

\author{J. Varela}
\affiliation{Centro de Estudios de Física del Cosmos de Aragón (CEFCA), 1 Plaza San Juan, 44001 Teruel, Spain}
\email{jvarela@cefca.es}



\begin{abstract}
We present a systematic study of globular cluster (GC) systems in nearby late-type galaxies within 5 Mpc. Our sample comprises NGC 2403, NGC 4236, NGC 4244, NGC 4449, and the M81 Triplet, all part of the Javalambre Photometric Local Universe Survey (J-PLUS) DR2 footprint. Using 12-band optical photometry, we design custom source catalogues optimized for crowded and high-background regions and apply photometric zero-point, extinction, and aperture corrections to ensure consistent measurements across all fields. We apply a Multivariate GC candidate selection pipeline based on Principal Component Analysis (PCA) of 66 independent color combinations, guided by a reference sample of 100 spectroscopically confirmed GCs. We identify a total of 1,141 GC candidates across the sample of seven galaxies. We assess sample completeness and contamination, and derive completeness-corrected GC luminosity functions. We further study the candidates' color properties, the radial profile of their host galaxies, and GC-galaxy scaling relations. We also identify a GC candidate, possibly associated with the tidal features around NGC 4449, suggesting an external origin linked to the accretion of a low-mass satellite. The results argue that wide-field multi-band photometric surveys, combined with Multivariate Analysis, provide a scalable framework for GC systems identification in late-type galaxies.  By expanding the census of GC candidates in nearby galaxies, we set the groundwork for studies of their ages, metallicities, and galaxy assembly histories.
\end{abstract}

\keywords{\uat{Galaxies}{573} --- \uat{Galaxy groups}{597} --- \uat{Globular star clusters}{656} --- \uat{Late-type galaxies}{907} --- \uat{Multi-color photometry}{1077} --- \uat{Star clusters}{1567}}


\section{Introduction} \label{sec:intro}
Globular Clusters (GCs) are among the oldest structures in the known Universe~\citep{larsen2001g1}, with ages exceeding $\sim 10$ Gyr~\citep{brodie2006extragalactic, chies2011optical, powalka2017next, gratton2019globular}, their formation occurs between redshift $z \approx 1-3$~\citep{reina2019formation, valenzuela2025globular}, with models presenting surviving GCs at $z \sim 12$~\citep{valenzuela2024galaxy}, with mostly metal-poor and blue subpopulations~\citep{reina2019formation, burkert2020high}, proto-GCs have been observed with James Webb Space Telescope (JWST) at $z \sim 10$~\citep{adamo2024bound}. GCs are dense, compact \citep[$r_\mathrm{vir} \sim 10$ pc,][]{portegies2010young} stellar systems of thousands to millions of stars, bound within a single gravitational field~\citep{portegies2010young}, exhibiting a spherical stellar distribution, usually associated with the galactic bulge and halo~\citep{krause2020physics}.
 
The assembly of GC systems (GCSs) traces the early stages of their host galaxies~\citep{harris1991globular, usher2023rubin}, and broadly coincides with the peak of cosmic star formation~\citep[$z \sim2 - 2.5$,][]{madau2014cosmic, joschko2024cosmic}. Cosmological simulations \citep[e.g.,][]{wang2016dragon, pfeffer2018mosaics, li2019formation, chen2023formation, doppel2023modelling, valenzuela2025globular} have provided insights into the epoch and the mechanisms of GC assembly.
As GCs are thought to be the surviving clusters from the early Universe, while young massive clusters \citep[YMCs,][]{whitmore1999luminosity} are commonly viewed as their present-day analogs.
As long-lived relics, GCSs can retain information about conditions of their host galaxies' formation, providing valuable constraints on their environments and evolutionary histories \citep{caso2019scaling, calderon2020early, de2022scaling}.

The global properties of GCSs reflect current galaxy features, such as the correlation between the total mass of a GCS and the mass of its host halo
~\citep{blakeslee1997globular, spitler2009new, georgiev2010globular, hudson2014dark, harris2015dark, forbes2018globular, berek2024should, zaritsky2022revisiting, saifollahi2025euclid, dornan2026globular}. The age-metallicity relation of GCSs acts as a tracer of stellar mass growth, chemical enrichment, and evolutionary history by accessing events such as accretion episodes \citep{kruijssen2019formation}. Photometric colors can act as metallicity proxies, 
with bluer and redder colors indicating metal-poor and metal-rich GCs, respectively.
Generally, photometric determination of the age-metallicity relation is dependent on stellar population models \citep{peng2006acs, adamo2023ages}.

The formation and assembly of GCSs are commonly described as a two-phase process \citep{forbes2010accreted, forbes2011evidence, forbes2018globular, chen2022modeling, parmentier2025cracking}. In the \textit{in situ} phase, GCs form within their host galaxies during the early stages of galaxy evolution, also resulting in redder GCSs. 
GCs are accreted, in the \textit{ex situ} phase, by interactions and minor mergers, in which lower-mass systems (e.g., dwarf galaxies) are assimilated, having metal-poor GCs as sub-products.

Studies of GCSs typically target giant early-type galaxies \citep[ETGs,][]{forbes2017large, beasley2020globular, lim2025spatial}, where GCs are more numerous ($10^{2}-10^{5}$) and more readily identified due to their host smoother stellar light profiles.
In contrast, late-type galaxies (LTGs) are less commonly studied~\citep{chies2022j, caso2023globular}, as they host fewer GCs ($10-10^{3}$) and exhibit complex stellar and gas structures that obstruct their detection \citep{beasley2020globular, larsen2025euclid}.
Research on late-type spirals often focuses on disk star clusters \citep{olsen2004globular, adamo2017legacy, gonzalez2017relation, gonzalez2019spectroscopy, lomeli2022luminosity}, frequently with limited spatial coverage.

\begin{figure}
    \centering
    \includegraphics[width=\linewidth]{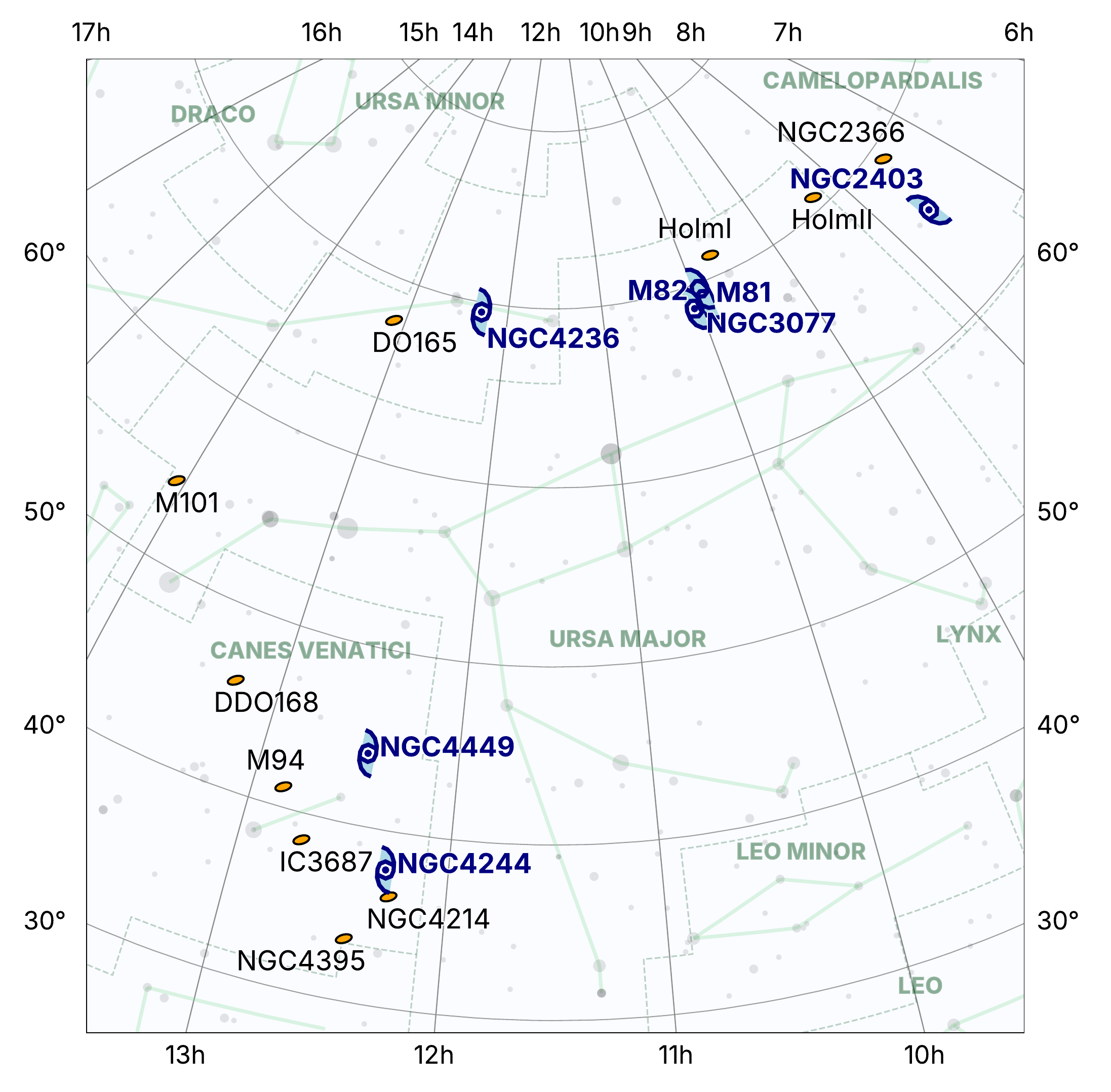}
    \caption{Sky Map of the region where the galaxies in the sample (Blue Spirals) are located, along with other field galaxies (Orange Ellipses) and constellations.}
    \label{fig:skymap}
\end{figure}

In this work, we analyze seven nearby galaxies: NGC 2403, NGC 4244, NGC 4449, NGC 4236, and the M81 Triplet (M81, M82, NGC 3077); see Figure~\ref{fig:skymap}, and Table~\ref{tab:galaxies_prop} for galaxies' properties. NGC 2403 and the M81 Triplet are associated with the same cosmic filamentary structure \citep{de2014low, veronese2023extended, lanzetta2025introducing}, placing part of our sample within a large-scale environment.
NGC 4449 was the first known low-mass Large Magellanic Cloud-type galaxy exhibiting evidence of ongoing accretion from a companion satellite \citep{martinez2012dwarfs}.

This paper is organized as follows. Section~\ref{sec:data} describes the survey, data, and catalogue construction. Section~\ref{sec:methodology} outlines the candidate selection procedure. Section~\ref{sec:results} presents the results, while Section~\ref{sec:disc} discusses their implications relative to previous studies of the GC scaling relations. Section~\ref{sec:summary} summarizes the main conclusions.

\begin{deluxetable*}{llcccccc}
\tablecaption{
Physical and observational properties of the sample.
\label{tab:galaxies_prop}}
\tablehead{
\colhead{\shortstack{Galaxy \\ (1)}} &
\colhead{\shortstack{Morphology \\ (2)}} &
\colhead{\shortstack{RA [deg] \\ (3)}} &
\colhead{\shortstack{Dec [deg] \\ (4)}} &
\colhead{\shortstack{d [Mpc] \\ (5)}} &
\colhead{\shortstack{$\mathrm{log}(M_{\mathrm{halo}})$ [$M_\odot$] \\ (6)}} &
\colhead{\shortstack{$m_V$ [Mag] \\ (7)}} &
\colhead{\shortstack{$R_\mathrm{eff}$ [kpc] \\ (8)}}
}
\startdata
               NGC 2403 & SAB(s)cd & 114.213 & 65.602 & 3.19 & 11.53 & 8.04 & 2.10 \\
               NGC 4236 & SB(s)dm & 184.175 & 69.462 & 4.41 & 11.39 & 10.08 & 1.95 \\
               NGC 4244 & 	SA(s)cd & 184.372 & 37.807 & 4.31 & 11.34 & 10.38 & 1.80 \\
               NGC 4449 & IBm & 187.046 & 44.093 & 4.27 & 11.42 & 9.64 & 1.95 \\
               M81 & SA(s)ab & 148.888 & 69.065 & 3.70 & 12.56 & 6.77 & 4.65 \\
               M82 & Irr & 148.971 & 69.679 &  3.61 &  10.59 & 12.10 & 3.30 \\       
               NGC 3077 & I0 & 150.829 & 68.734 & 3.85 &  11.36 & 11.98 & 1.80 \\
\enddata

\tablecomments{
Columns (2) and (7) are sourced from the NASA/IPAC Extragalactic Database (NED). Distances in Column (5) and halo masses in Column (6) are adopted from \cite{mutlu2021resolved}. The effective radii in Column (8) are derived from the virial radii reported in \cite{mutlu2021resolved} using the $R_{\mathrm{eff}} \approx 0.015 R_{\mathrm{vir}}$ scaling relation from \cite{kravtsov2013size}. 
}
\end{deluxetable*}

\section{Data} \label{sec:data}
With the Javalambre-Photometric Local Universe Survey ~\citep[J-PLUS,][]{cenarro2019j} 12-band system and sample galaxies within the J-PLUS Data Release 2 (DR2, \citealt{2021A&A...654A..61L}) footprint, we develop a framework for extragalactic GC candidates identification. In this work, we include GAIA's Early Data Release \citep[EDR3,][]{brown2021gaia}, Euclid's Early Release Observation (ERO), and JWST observations as complementary data, when available, and literature reports of spectroscopically confirmed GCs in the sample galaxies.

\subsection{J-PLUS} \label{subsec:jplus}
J-PLUS is a photometric survey projected to observe $9500 \ \mathrm{deg^2}$ of the northern hemisphere sky, carried out with the $83 \ \mathrm{cm}$ diameter Javalambre Auxiliary Survey Telescope (JAST80, \citealt{t80cam}) at the \textit{Observatorio Astrofísico de Javalambre} (OAJ, \citealt{oaj}).
J-PLUS offers 12 filters, 5 Sloan-based~\citep{york2000sloan} broad (uJAVA, gSDSS, rSDSS, iSDSS, zSDSS) and 7 narrow (J0378, J0385, J0410, J0430, J0515, J0660, J0861), which cover the optical spectrum ($3500 - 10000 \ \text{\AA}$). The observation pixel scale is $0.55 \ \mathrm{arcsec \ pix^{-1}}$~\citep{cenarro2019j}, {with observation requirements of airmass lower than 1.5 and seeing better than 1.5 arcsec, with median seeing of 0.71 arcsec in the V-band~\citep{cenarro2019j}.}

\subsubsection{Photometry} \label{subsec:photome}
J-PLUS provides automatically generated source catalogues produced with Source-Extractor \citep[\texttt{SExtractor},][]{bertin1996sextractor}. While these catalogues are effective for general field analyses, they are incomplete in high surface-brightness regions (e.g., the centers of spiral galaxies), where GC candidates are often missed. However, they remain useful for photometric calibration (see Section \ref{subsubsec:calib}). 
To overcome this limitation, we develop a pipeline dedicated to improving source detection in the central regions of LTGs, where GCs are more likely to be found. 
For M81, the automatic pipeline recovered virtually no point sources within an ellipse with an equivalent radius of 7.1 arcmin, approximately 1.47 times the galaxy’s effective radius. In contrast, the designed pipeline recovered over 4,000 point-like sources within a circular region of the same radius.

To build our photometric catalogue, we use \texttt{SExtractor}.
A \texttt{stacked} image, made by combining seven ({gSDSS}, {J0515}, {rSDSS}, {J0660}, {iSDSS}, {J0861}, and {zSDSS}) J-PLUS filters, assists in the source detection with increased signal-to-noise ratio, and is being used as the default filter. The morphometric parameters derived by \texttt{SExtractor}, such as Class Star and Full Width at Half Maximum (FWHM), are controlled to confirm that the stacking process did not affect the source's radial profile, and are afterwards used for candidate constraints. 
By configuring \texttt{SExtractor}, we recover previously lost sources by the automatic pipeline, providing a more complete sample for our study. 
Adjacent fields are included, if available, to increase the sample coverage for GC candidate identification and improve contaminant estimation. Catalogue summary in Table \ref{tab:photometry_res}.

A 6-pixel aperture diameter is the standard, as it doubles the typical seeing during the observation of the different filters (for the J-PLUS pixel scale), a proportion that minimizes the photometric errors for point-sources with brightness range expected for GCs~\citep{lopez2019j}. The resulting magnitudes are defined with an arbitrary zero-point obtained from each field image, before applying the additional zero-point correction (Section \ref{subsubsec:calib}) derived from the calibrated J-PLUS catalogues.

\subsubsection{Calibration} \label{subsubsec:calib}
We perform a zero-point correction by comparing the magnitude values obtained from our \texttt{SExtractor} run with those from the already calibrated J-PLUS catalogues, using the same aperture diameter. We look for systematic differences in the magnitudes of bright and relatively isolated point-like sources, present in both catalogues. The mean value of these differences, calculated iteratively to reject outliers, is assumed as the zero-point correction to standardize our instrumental magnitudes.

\begin{figure}
    \centering
    \includegraphics[width=\linewidth]{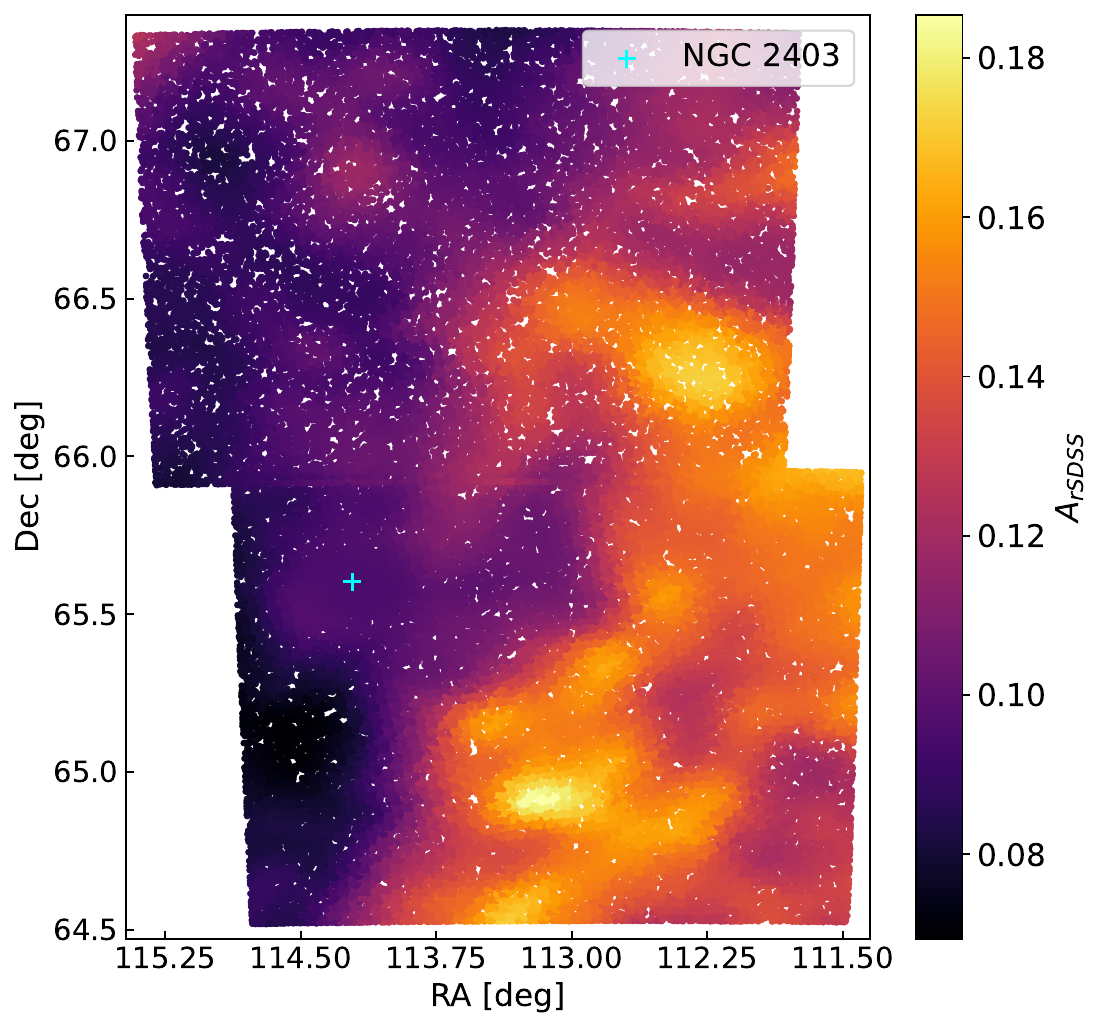}
    \caption{The effect of gas and dust on NGC 2403 observations. Displaying the extent of extinction in the rSDSS filter, highlighting variations in magnitude across the field.}
    \label{fig:reddening}
\end{figure}

Afterwards, we apply an extinction correction to mitigate the absorption effects on the observed magnitudes, due to MW gas and dust (Figure \ref{fig:reddening}). To estimate each field's $\mathrm{E_{B-V}}$ galactic extinction value, we use the NASA/IPAC Infrared Science Archive (IRSA) web tool, based on the models of \cite{schlegel1998maps}. We transform the output $\mathrm{E_{B-V}}$ results into filter-dependent values for 12 J-PLUS bands.

Next, we calculate aperture corrections from bright and relatively isolated point-sources, distributed all over the field. The aperture corrections range is $\sim0.2 - 0.4$ mag (Table \ref{tab:photometry_res}), depending on the seeing conditions.

\subsection{Ancillary Data} \label{subsubsec:auxdata}
We incorporate astrometric data from GAIA EDR3 to distinguish foreground stars from background galaxies. GAIA's proper motion (pm) measurements allow us to identify contaminating sources, particularly stars with photometric properties similar to GCs (e.g., K-type stars).
In addition, space-based imaging from Euclid and JWST provides deeper observations and higher spatial resolution, where GCs appear as semi-resolved sources, enabling visual separation from non-GC contaminants (Further discussion in Section~\ref{subsec:vis_inspec}).

\begin{deluxetable*}{lcccccc}

\tablewidth{0pt}
\tablecaption{
Summary of J-PLUS observational and photometric properties for the target sample. 
}

\label{tab:photometry_res}
\tablehead{
\colhead{\shortstack{Galaxy \\ (1)}} & 
\colhead{\shortstack{Detected Sources \\ (2)}} & 
\colhead{\shortstack{Adjacent Field \\ (3)}} & 
\colhead{\shortstack{FWHM Mean \\ (4)}} & 
\colhead{\shortstack{ZP \\ (5)}} & 
\colhead{\shortstack{$\mathrm{Mag_{aper}}$ \\ (6)}} & 
\colhead{\shortstack{$\mathrm{A_{rSDSS}}$ \\ (7)}}
}
\startdata
         NGC 2403 & 67737 & Yes & 1.05$^\dagger$; 1.25$^\star$ & 0.026$^\dagger$; 0.043$^\star$  & 0.256$^\dagger$; 0.337$^\star$ & 0.113\\
         NGC 4236 & 19879 & No & 1.16 & 0.029 & 0.294 &  0.037 \\
         NGC 4244 & 20546 & No & 1.41 & 0.056 & 0.431 & 0.051 \\
         NGC 4449 & 17456 & No & 1.41 & 0.055 & 0.428 & 0.033 \\
         M81 & 52735 & Yes$^a$ & 1.12$^\dagger$; 1.31$^\star$ & 0.018$^\dagger$; 0.041$^\star$ & 0.208$^\dagger$; 0.305$^\star$ & 0.172\\
         M82 & 52735 & Yes$^a$ & 1.12$^\dagger$; 1.31$^\star$ & 0.018$^\dagger$; 0.041$^\star$ & 0.208$^\dagger$; 0.305$^\star$ & 0.172\\
         NGC 3077 & 52735 & Yes$^a$ & 1.12$^\dagger$; 1.31$^\star$ & 0.018$^\dagger$; 0.041$^\star$ & 0.208$^\dagger$; 0.305$^\star$ & 0.172\\
\enddata

\tablecomments{
All measurements in columns (4) to (7) refer to the rSDSS band. (2): Total number of detections. (4): Mean FWHM in arcseconds from PSFEx. (5): Photometric zero-point (ZP) correction. (6): Aperture magnitude correction. (7): Galactic extinction ($\mathrm{A_{rSDSS}}$). Values marked with $\dagger$ and $\star$ represent the main and adjacent fields, respectively. The superscript $a$ indicates galaxies located within the same J-PLUS field. 
}
\end{deluxetable*}

\subsection{Spectroscopically Confirmed GCs} \label{subsec:spec_conf_gcs}
\begin{figure}
    \centering
    \includegraphics[width=\linewidth]{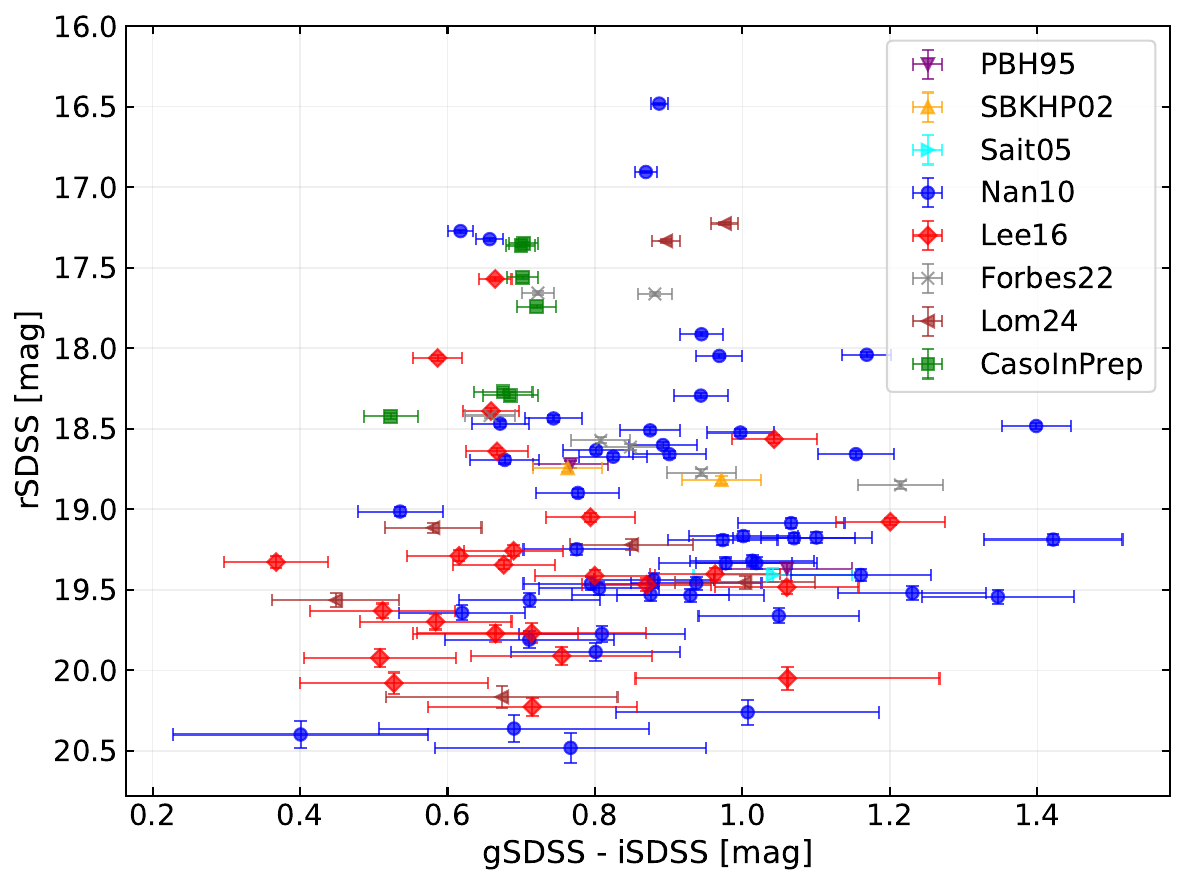}
    \caption{CMD of the 100 spectroscopically confirmed GCs used for candidate selection. PBH95: \cite{perelmuter1995kinematics}, SBKH02: \cite{schroder2002spectroscopy}, Sait05: \cite{saito2005subaru}, Nan10: \cite{nantais2010spectroscopy}, Lee16: \cite{lee2016spectroscopic}, Forbes22: \cite{forbes2022low}, Lom24: \cite{lomeli2024ages}, CasoInPrep: \cite{casoinprep}.}
    \label{fig:spec_conf_gcs}
\end{figure}

Following \cite{chies2022j}, we adopt a sample of spectroscopically confirmed GCs to assist the selection of new candidates in the Multivariate Analysis (later discussed in Section \ref{subsec:pca}).
The selected spectroscopically confirmed GCs are observed in previous M81 Triplet and NGC 2403 studies
\citep[][]{perelmuter1995kinematics, schroder2002spectroscopy, saito2005subaru, nantais2010spectroscopy, lee2016spectroscopic, forbes2022low, lomeli2024ages, casoinprep}. 
The initial sample comprised 168 spectroscopically confirmed GCs, however, some objects were rejected due to missing J-PLUS photometry or large uncertainties that could compromise subsequent statistical selection.
We restrict the color of the sources to $\mathrm{gSDSS - iSDSS} > 0.25  \ \mathrm{mag}$ (as one object is a spectroscopically confirmed YMC)
We also require $\mathrm{pm} < 3.6\,\mathrm{mas/yr}$, while allowing sources without proper motion measurements.
{The GC candidates of \cite{lee2016spectroscopic} with spectroscopic measurements were matched with GAIA to identify objects with significant proper motions. To do so, we apply a $3\sigma$ rejection criterion, which has proven to be fulfilled by spectroscopically confirmed GCs with ACS-HST photometry \citep{nantais2010spectroscopy}, even when they are embedded in the disk of M81 \citep[see][]{caso2024globular}. In order to to compare the number of sources rejected by this criterion with the expected number of Galactic stars in that region, we simulate the latter distribution by means of the Besan\c{c}on model \citep{robin2003synthetic}, accessed via their webpage\footnote{\url{https://model.obs-besancon.fr/ws/}}. The brightness function of the expected Galactic stars and the point sources rejected from our photometric catalogue are comparable, suggesting that the foreground star contamination that remains after the proper motion rejection criterion should be minor. A more complete analysis of this is going to be presented in \cite{casoinprep}.}
Figure \ref{fig:spec_conf_gcs} displays the 100 spectroscopically confirmed GCs in a color–magnitude diagram (CMD), which occupy a relatively narrow region of color space, reflecting typical GC properties and defining the region used to guide candidate selection.
The sample of spectroscopically confirmed GCs does not represent the complete expected GC Luminosity Function (GCLF), as it is limited to objects with measured photometry in the catalogue. Consequently, the J-PLUS' limiting magnitude may restrict the sample, while spectroscopic observations tend to be confined to the brighter objects, resulting in the underrepresentation of fainter objects. The selected GCs are brighter than r=20.5 mag, consistent with the magnitude regime where completeness for GCs in the halo is above 90\%, although completeness decreases for objects embedded in the disk of M81 (see Table \ref{tab:comp}).

\section{Methodology} \label{sec:methodology}

\subsection{Selection in Color and Magnitude space}
Traditionally, extragalactic GCs are selected by restricting the sample in color and magnitude space.
The characteristic GC colors, related to stellar populations and their metallicity and kinematics~\citep{pota2013sluggs, forbes2018globular, chen2022modeling}, are well-documented in the literature and remain broadly consistent across diverse environments~\citep{peng2006acs, chies2011optical, alves2011spectra, forte2017supra, floyd2024phangs, hunt2024euclid, libralato2024jwst, harris2025pearls, larsen2025euclid, saifollahi2025euclid}. This consistency allows the extrapolation of these relations, helping to identify new GC candidates.

As we explore color indices, we look for magnitude combinations that act as ideal color separators, which are colors capable of separating different types of objects (e.g., stars, galaxies, and GCs) in different regions of the color space.
Previous works such as \cite{munoz2013next}, \cite{cantiello2018vst}, \cite{gonzalez2017relation, gonzalez2022relation}, and \cite{saifollahi2024euclid} explore specific color combinations, often including infrared (IR) filters, that are effective in distinguishing GC-like sources from other types of sources. 

{Extending from previous studies in a six-filter LSST-like ($ugrizY_E$) photometry~\citep[e.g.,][]{schweder2026contribution}, combined the Euclid $Y_E$ and J-PLUS $ugriz$ photometry~\citep{florianoinprep}. For the study of NGC 2403, the only galaxy in the Euclid ERO footprint, the covered area is $0.67\,\mathrm{deg}^2$ \citep[$\sim 17\%$ of the total J-PLUS field of view,][]{hunt2024euclid}.}

\subsection{Multivariate Color Analysis with PCA} 
\label{subsec:pca}

\begin{figure}
    \centering
    \includegraphics[width=\linewidth]{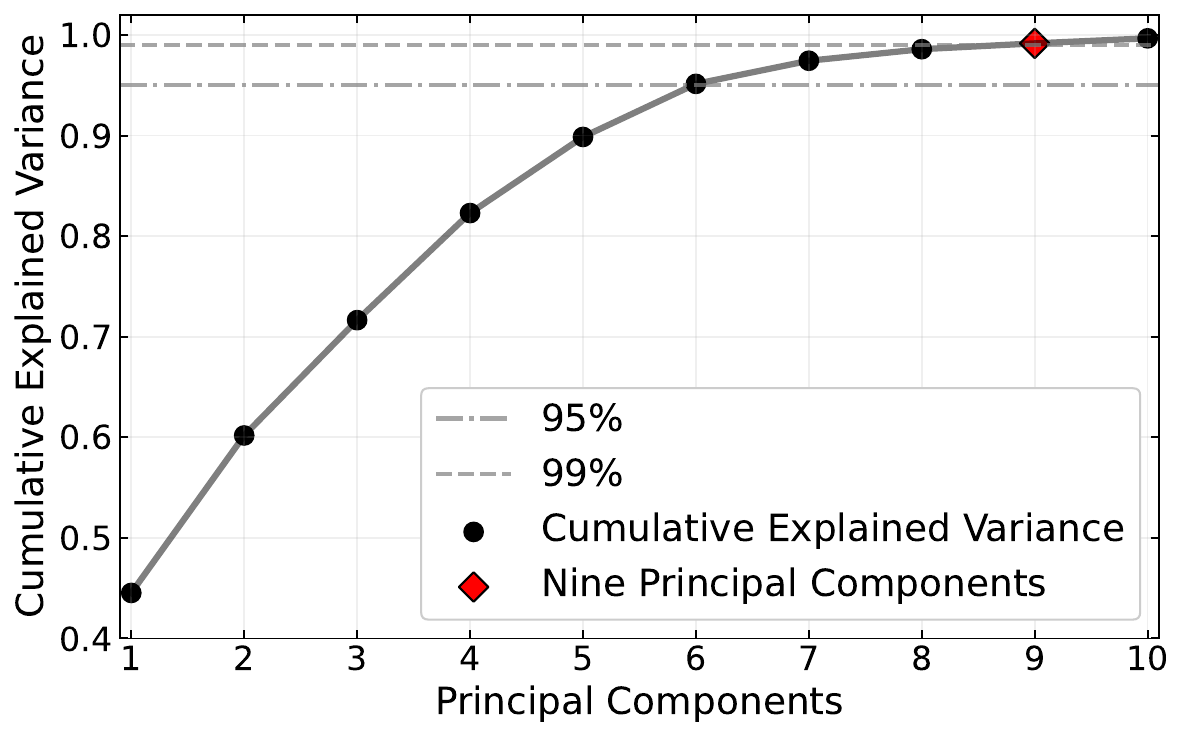}
    \caption{Cumulative variance explained by the PCs derived from the dataset. Horizontal dashed lines indicate the 95\% and 99\% cumulative variance levels.}
    \label{fig:variance}
\end{figure}

The methodology used in this work is based on the approach developed in \cite{chies2022j} and revisited by \cite{schweder2026contribution}. 
We create a multivariate color space with the 66 color indices available in J-PLUS. We use Principal Component Analysis \citep[PCA,][]{pearson1901liii, jolliffe2016principal} as a dimensionality reduction tool to project the 66-dimensional color space onto a space of principal components (PCs). 
Candidate selection is set across nine dimensions, where the cumulative explained variance exceeds the 99\% threshold (Figure \ref{fig:variance}).

PCA uses linear transformations to preserve features between neighboring points across dimensions, ensuring proximity between similar objects in the reduced space. 
Following the iterative approach established by \cite{chies2022j}, we flag unidentified sources as potential GC candidates among the 50 nearest neighbors to a spectroscopically confirmed GC.

By using Multivariate Analysis, we evaluate multiple color properties simultaneously, which reduces the likelihood of excluding clusters with unusual colors due to systematic observational errors or unique characteristics. 
With colors, we observe the source's intrinsic properties, whereas the use of magnitudes could introduce a bias for brighter objects.
All galaxies are subject to the analysis in a single run due to the use of a consistent spectroscopic reference sample and the use of a homogeneous photometric pipeline across all datasets.

We pre-filter the sample to reduce probable contamination from foreground stars and background galaxies. We require that the sources have GAIA's proper motions of $\mathrm{pm} < 3.6\,\mathrm{mas/yr}$, or no proper motion measurement, Class Star $> 0.75$, and $\mathrm{FWHM} < 4$ pixels. And, sources must have valid photometry in at least 11 of the 12 J-PLUS filters. 
To avoid large photometric uncertainties, we restrict the sample to $\mathrm{rSDSS} < 21$.
We input missing magnitude values using the Random Forest-based \textit{MissForest}~\citep{stekhoven2012missforest} \texttt{Python} library. Following \cite{chies2022j}, no significant selection bias is expected, as only objects with a single missing magnitude are retained.

\begin{figure}
    \centering
    \includegraphics[width=\linewidth]{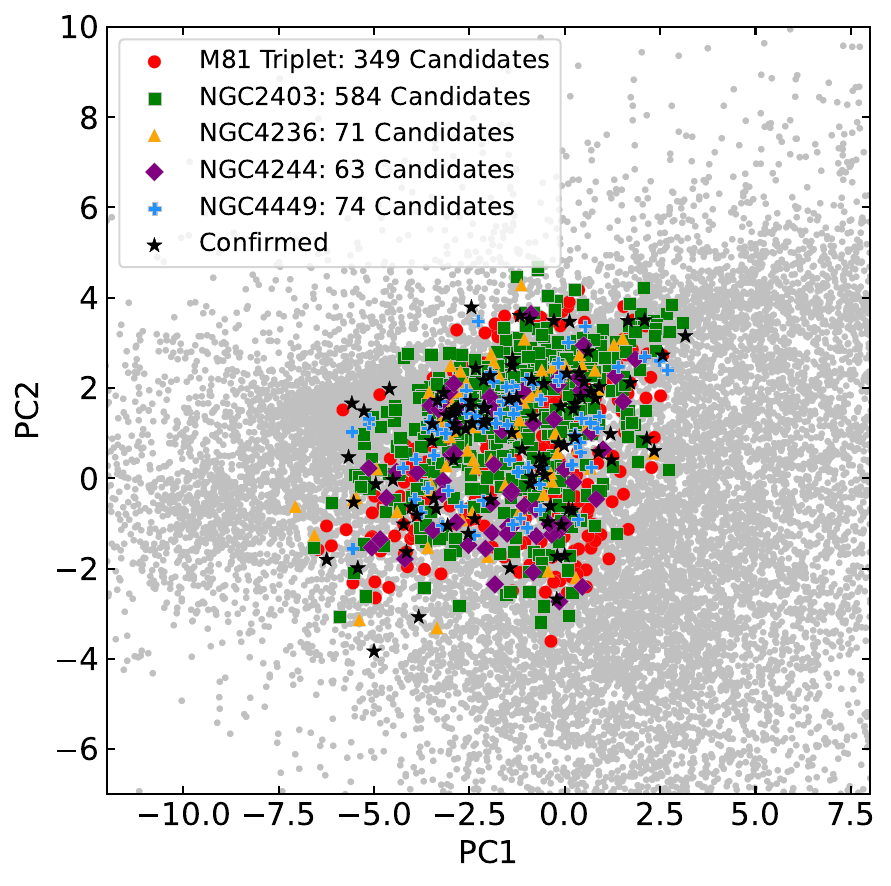}
    \caption{Resulting PC1 vs. PC2 Projection from the Multivariate Analysis. Candidates and confirmed GCs are color and shape-coded to the labels in the image. The gray points display the full analyzed sample.}
    \label{fig:pca}
\end{figure}

We selected candidates in the pre-filtered merged catalogue{, with $\sim 22\mathrm{k}$ sources from the seven galaxies,} based on their proximity to spectroscopically confirmed GCs in PC space (Figure~\ref{fig:pca}). 
The number of candidates identified is M81 Triplet: 349, NGC 2403: 584, NGC 4236: 71, NGC 4244: 63, NGC 4449: 74, totaling 1,141. Values and fractions relative to the original sample are in Figure~\ref{fig:pca} and Table~\ref{tab:number_of_cand_pca}.
{This work improves on the selection methodology by \cite{chies2022j} through the use of 66 color-based dimensions instead of 12 magnitude-based dimensions, seeking to reduce the bias for bright objects, and the greater number of dimensions expands the parameter space, allowing for more patterns to shape the selection. For the M81 Triplet, part of the sample of both studies, we obtain 44\% of the candidates with $\mathrm{pm} >3 \cdot \mathrm{pm_{err}}$, whereas for the previous study the percentage obtained is 68\%, limited to objects with $\mathrm{pm} < 3.6$ and $\mathrm{pm} = NaN$, indicating a selection with fewer contaminants in the final sample in this current iteration.}

\subsection{{Completeness \& Contamination}} \label{subsec:comp_cont}
To estimate sample completeness, we inject $25{,}000$ artificial sources into the rSDSS J-PLUS images. 
The sources are modeled as Gaussian profiles using the \textit{SciPy} library~\citep{virtanen2020scipy}. Their magnitudes are randomly assigned to reproduce those of spectroscopically confirmed objects, while their FWHM values are drawn from a Gaussian distribution centered on the peak of the stacked FWHM distribution of the candidate sample. Source recovery is then assessed by comparing the original and supplemented catalogues.

\begin{figure}
    \centering
    \includegraphics[width=\linewidth]{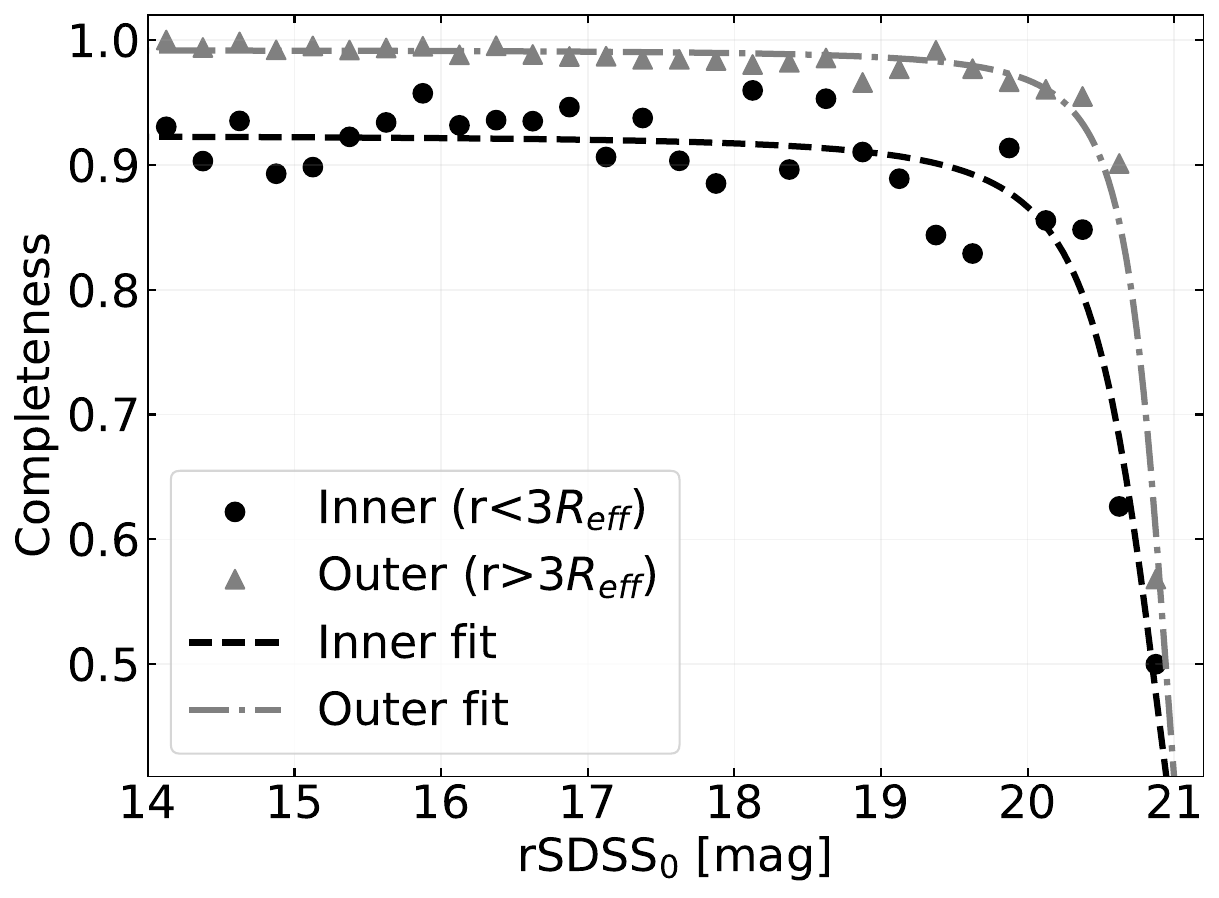}
    \caption{Completeness curves for NGC 2403, covering an inner region with distances less than $3R_{\mathrm{eff}}$ and an outer region with distances greater than the threshold.}
    \label{fig:complet}
\end{figure}

Figure \ref{fig:complet} shows the obtained completeness (here for NGC 2403; complete results are listed in Table \ref{tab:comp}), in two regimes: within three effective radii, where GCs are more likely, but detection is obstructed by complex backgrounds, and an outer region, serving as a baseline, with more uniform backgrounds. 
By comparing the detection efficiency between these two regions, we quantify the expected fraction of missing candidates across the sample.
The completeness function shown in Figure \ref{fig:complet} is based on the works of \cite{fleming1995ccd}.

{We also generate a mock catalogue of randomly distributed sources that reproduce the spatial coverage of the observed field. The mock field allows us to evaluate the effective observed area and, alongside regional object counts, determine the contamination fraction arising from candidate selection (see Section \ref{subsec:radprof}, Table \ref{tab:sersic}).}

\begin{deluxetable}{lcccc}
\tablecaption{Photometric completeness analysis.\label{tab:comp}}

\tablehead{
\colhead{Galaxy} &
\multicolumn{2}{c}{$r<3R_{\mathrm{eff}}$} &
\multicolumn{2}{c}{$r >3R_{\mathrm{eff}}$} \\
\cline{2-3} \cline{4-5}
\colhead{(1)} &
\colhead{90\% (2)} &
\colhead{50\% (3)} &
\colhead{90\% (4)} &
\colhead{50\% (5)}
}
\startdata
          NGC 2403     & 19.417 & 20.850 & 20.515 & 20.943 \\
          NGC 4236     & 19.938 & 20.604 & 20.293 & 20.708 \\
          NGC 4244     & 20.199 & 20.940 & 20.579 & 21.026 \\
          NGC 4449     & 19.774 & 20.860 & 20.443 & 20.858 \\
          M81          & 19.796 & 20.810 & 20.450 & 20.857 \\
          M82          & 20.437 & 20.904 & 20.287 & 20.851 \\
          NGC 3077     & 20.155 & 20.923 & 20.290 & 20.853
\enddata
\tablecomments{
Columns (2) to (5) report recovery fractions in the rSDSS band, representing the magnitude limits at which 90\% and 50\% of artificial sources are recovered.
}
\end{deluxetable}

To quantify Milky Way stellar contamination in our candidate selection, we compared candidate counts against synthetic stellar population predictions from the Besançon model~\citep{robin2003synthetic}. The model was constrained in color space to match our candidate selection criteria, and both the observational dataset and synthetic catalog were filtered using {proper motion significance cuts ($\mathrm{pm} >3 \cdot \mathrm{pm_{err}}$ and $\mathrm{pm} < 3.6$) and matched across magnitude bins}. To account for selection effects, synthetic stellar counts were re-scaled per magnitude bin using the fraction of candidates from our PCA methodology and the pre-filtered sample. Across five of the target GC systems, the number of selected candidates demonstrates agreement with the model predictions. The primary exception is NGC 2403, which exhibits a higher number of candidates than predicted by the model, consistent with this field harboring the highest overall foreground stellar contamination in our sample. {For the range of proper motions of our GC candidates}, the estimated total number of foreground contaminants across the target fields is as follows: 238 for NGC 2403, 110 for the M81 Triplet, 50 for NGC 4236, 25 for NGC 4449, and 12 for NGC 4244.

\section{Results} \label{sec:results}
\subsection{Visual Inspection} \label{subsec:vis_inspec}
{We visually inspect the selected candidates using JWST images for NGC 4449 and Euclid images for NGC 2403.} The classification is made using visual clues of the objects, such as their apparent morphology, which is very distinct for galaxies.
Saturation in the object can be used as an indicator of a probable star.
To identify probable GCs, we search for objects exhibiting approximately round morphologies, unsaturated surface brightness profiles, and hints of semi-resolved stellar substructures in their outskirts.

NGC 2403 Euclid imaging includes 91 selected GC candidates, where we visually identify 64 promising GC candidates, with measured mean proper motion $\langle \mathrm{pm} \rangle = 1.54 \pm 0.96 \,\mathrm{mas/yr}$ for 52 objects, while 12 lack proper motion. Sixteen are tagged as stars with $\langle \mathrm{pm} \rangle = 2.11 \pm 0.81 \,\mathrm{mas/yr}$. Six galaxies are identified, all of which have no proper motion measurements. Five objects remain with unclear classification, with 4 of them presenting $\langle \mathrm{pm} \rangle = 1.76 \pm 0.42 \,\mathrm{mas/yr}$. The measured confidence degree of the selection lies between $70.3-75.8\%$. 

\begin{figure}
    \centering
    \includegraphics[width=0.32\linewidth]{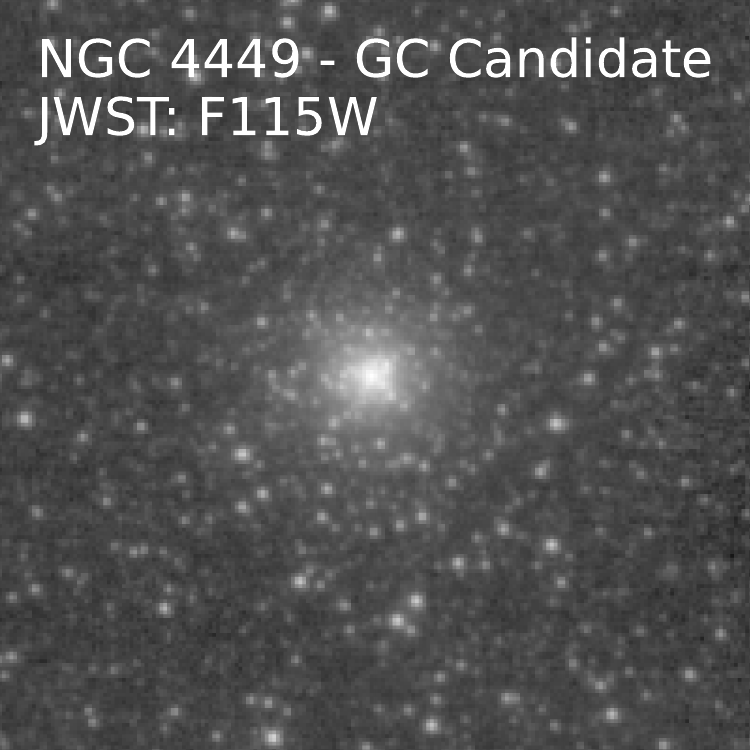}
    \includegraphics[width=0.32\linewidth]{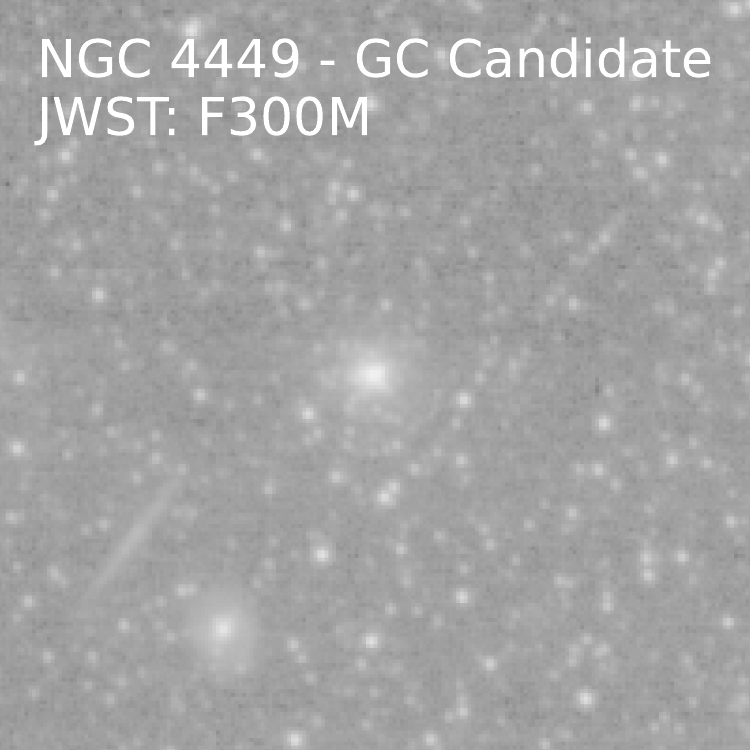}
    \includegraphics[width=0.32\linewidth]{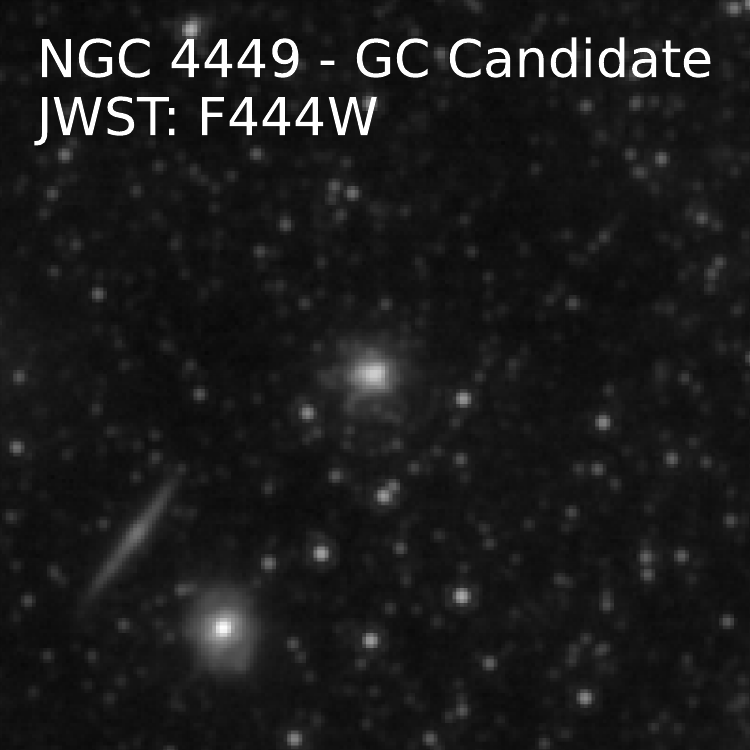}
    \caption{Cutouts of one NGC 4449 selected candidate. Images from ESA JWST Science Archive, Program 01783. {The specific observations analyzed can be accessed via \dataset[doi: 10.17909/f0c1-2q25]{https://doi.org/10.17909/f0c1-2q25}}.}
    \label{fig:stamps}
\end{figure}

For NGC 4449, we obtain images from JWST, which enables visual inspection of some candidates, but with more limited spatial coverage and a lower number of candidates compared to NGC 2403. We identify six candidates in the {F115W}, {F300M}, and {F444W} bands. 
Figure \ref{fig:stamps} shows the matched object in the F115W, F300M, and F444W bands, with the three panels displaying the first three filters. The morphology of the sources is consistent with that expected for GCs.

{Given that the Euclid observations and JWST have limited coverage when compared to the studied fields from J-PLUS, we decide not to include the results obtained from the visual inspection as definitive results. We use the visual inspection as a means to certify the degree of reliability of the methodology, but to avoid losing the generality of the analysis, we opt not to force the visual inspection results into the final count of candidates.}

\subsection{Color Analysis}
We analyze the colors of the candidates {selected in Section \ref{subsec:pca}} with J-PLUS magnitudes. By investigating color distributions, we gain initial insights into metallicity and potential substructures within the GCSs of the host galaxies.

Figure \ref{fig:g-ixr_mosaic} and \ref{fig:g-ixi-z_mosaic} (the latter in Appendix \ref{sec:more_analysis}) present the relation of colors and magnitudes of the selected candidates in comparison to the complete pre-filtered sample used in the PCA analysis. Across all panels in both figures \ref{fig:g-ixr_mosaic} and \ref{fig:g-ixi-z_mosaic}, we observe a consistent trend in the candidate sample. 
The candidates cluster within narrow color ranges, predominantly at redder colors, consistent with expectations for old GC populations spanning metal-poor to moderately metal-rich regimes (see the discussion in Section \ref{subsec:metal}). However, red colors do not uniquely imply old ages, as they may reflect higher metallicity due to the age-metallicity degeneracy~\citep{powalka2017next, usher2024measuring},  which will be further explored in \cite{florianoinprep}.

Figure~\ref{fig:g-ixr_mosaic} shows that brighter GCs tend to display bluer colors. This trend may reflect populations with lower mass-to-light ratios, potentially indicating younger ages \citep{bianchini2017relation}. Although a local background estimation is performed during source extraction and photometry, this treatment may not fully remove the contribution of host-galaxy light. Residual contamination can therefore affect the measured colors of GC candidates, particularly in the inner regions where the galaxy surface brightness is higher. As a result, both the detection efficiency and the derived photometric properties may be affected, which should be considered when interpreting the observed trends. 
At magnitudes $\mathrm{rSDSS} \gtrsim 19.5$, the color scatter increases, probably due to larger photometric uncertainties. 
NGC 2403 and M81 Triplet show the largest number of objects and a slightly broader color distribution consistent with a richer GCS.  
The M81 Triplet comprises interacting galaxies with different morphological types, which could contribute to a broader distribution of properties.
NGC 4449 has a small, compact color locus, which is expected for a dwarf/irregular galaxy with fewer clusters.
From Figures \ref{fig:g-ixr_mosaic} and \ref{fig:g-ixi-z_mosaic}, we observe that fainter sources show a greater proportion of missing proper motion measurements. And we note that candidates with higher pm are more likely to be foreground star contaminants.

\begin{figure*}
    \centering
    \includegraphics[width=0.9\linewidth]{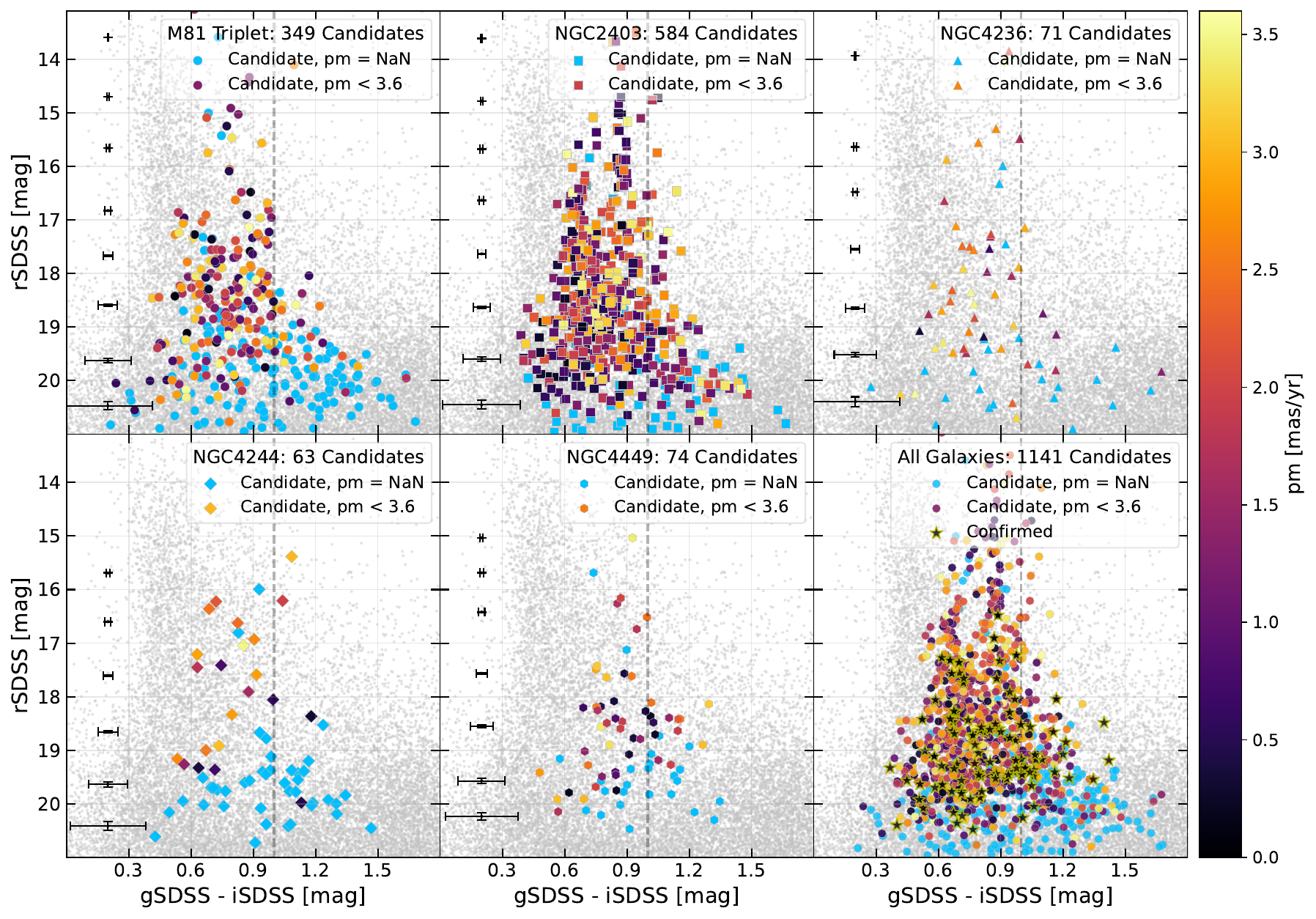}
    \caption{CMD of the complete analyzed sample, the selected GC candidates, and the spectroscopically confirmed GCs, according to the legend, displayed for the galaxies M81 Triplet, NGC 2403, NGC 4236, NGC 4244, and NGC 4449. The color scale indicates the measure of proper motion of the candidates. {The vertical dashed line displays a reference color used to show the candidates' color distribution.}}
    \label{fig:g-ixr_mosaic}
\end{figure*}

\subsection{Radial Profile Analysis} \label{subsec:radprof}
To analyze the radial distribution of GC candidates {derived from the Multivariate Analysis}, we use a randomly generated reference field to estimate bin areas and group sources into radial bins according to their projected galactocentric distance (see Section~\ref{subsec: gclf}). This approach allows the reconstruction of the radial density profile of the candidate population.

To characterize the spatial distribution of GC candidates, we fit a Sérsic profile \citep[adapted from][see Equation~\ref{eq:sersic_fit}]{sersic1963influence} to their radial surface density using \texttt{Python}'s SciPy fitting routines.
A constant term is included to account for background contamination ($\Sigma_{\mathrm{bg}}$), representing the expected contaminant contribution in the outer regions. 
For comparison, we fit a profile without background estimation ($\Sigma_{bg} = 0$) to approximate the expected GC density profile of the galaxy.

\begin{equation}
    {\displaystyle I(R)=\Sigma_{e}\exp \left\{-b_{n}\left[\left({\frac {R}{3R_{\mathrm{eff}}}}\right)^{1/n}-1\right]\right\}} + \Sigma_{bg}.
    \label{eq:sersic_fit}
\end{equation}

\begin{figure}
    \centering
    \includegraphics[width=\linewidth]{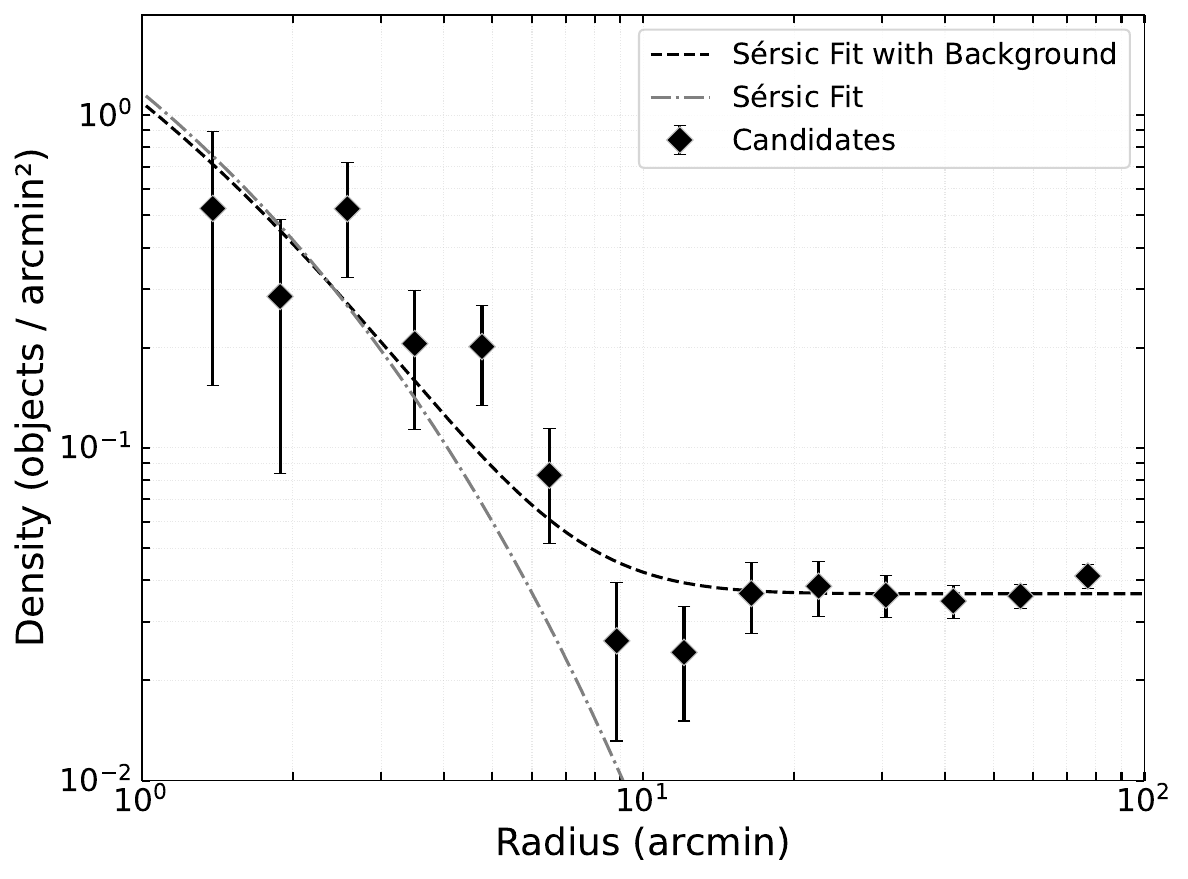}
    \caption{
    Radial density profile of the NGC 2403 candidates, including the Sérsic fit for each galaxy with corresponding background contamination estimates. With their associated Poisson error estimation.
    }
    \label{fig:sersc}
\end{figure}

The radial surface density of NGC 2403 GC candidates is shown in Figure \ref{fig:sersc}. The density declines with increasing radius until it reaches a plateau, indicating that contamination becomes dominant at large distances ($\sim8$ arcmin), however, genuine GCs may be found in the outskirts, given that GCSs can extend to tens of kpc (e.g., \citealt{caso2019scaling, de2022scaling}).

\begin{deluxetable}{lccc}
\tablecaption{Spatial distribution analysis and contamination estimates for GC candidates. \label{tab:sersic}}
\tablehead{
\colhead{\shortstack{Galaxy \\ (1)}} &
\colhead{\shortstack{$n$ \\ (2)}} &
\colhead{\shortstack{$\Sigma_{bg}$ [$10^{-3}$ arcmin$^{-2}$] \\ (3)}} &
\colhead{\shortstack{Reduced $\chi^2$ \\ (4)}} 
}
\startdata
         NGC 2403 & 2.2 & $36.4 \pm 1.8$ & 1.29 \\
         NGC 4236 & 2.7 & $9.0 \pm 1.5$ & 1.11 \\
         NGC 4244 & 2.5 & $6.8 \pm 1.2$ & 1.92 \\
         NGC 4449 & --- & $7.0 \pm 1.1$ & 0.83 \\
         M81 & 2.3 & $20.3 \pm 1.5$ & 1.77 \\
         M82 & --- & $22.0 \pm 1.6$ & 2.44 \\
         NGC3077 & --- & $23.4 \pm 1.4$ & 1.10 \\
\enddata
\tablecomments{
Results of the radial surface density profile fits. (2) Best-fit Sérsic index ($n$). (3) Mean background contamination ($\Sigma_{\mathrm{bg}}$). (4) The fit's Reduced $\chi^2$. 
}
\end{deluxetable}

Galaxies in denser fields show higher contamination due to increased source counts in the outer regions. The resulting Sérsic indices depend on the statistical robustness of the sample, and galaxies with lower candidate counts yield larger uncertainties. The NGC 4449, M82, and NGC 3077 Sérsic Indices are disregarded due to their irregular morphology, which cannot be well described by a Sérsic fit.

The $\Sigma_{bg}$ seems to correlate with the galaxy's position. Galaxies projected closer to the MW plane have larger contamination values, whereas galaxies at larger galactic latitudes have lower contamination estimates. This implies that a fraction of our candidates are actually Galactic stars, which is reasonable given the large proper-motion limit assumed in Section \ref{subsec:pca}. 
In face-on galaxies, GCs are seen projected directly over the galactic disk, increasing apparent central densities. In edge-on systems, GCs at small radii are likely underestimated due to higher noise affecting detection, similar to central regions in face-on galaxies. 
As they are nearby galaxies, they occupy a larger angular portion of the sky, increasing the estimates of contamination.

{To account for the incomplete spatial coverage in the GCLF-based number of GC candidates ($N_{GCs_{\mathrm{GCLF}}}$) estimated for NGC 2403 and the three galaxies of the M81 Triplet (discussed in Section \ref{subsec: gclf}), we apply a correction factor ($C_\mathrm{galaxy}$) to Equation \ref{eq:corr} based on the fitted Sérsic profile without the background estimation. Estimating the fraction of GCs located within $3R_{\mathrm{eff}}$ and $30'$, weighted by the area covered. We consider the correction factor in Equation \ref{eq:ngc}, where we derive the total number of GC candidates obtained from the parameters fitted in the GCLF. The galaxy-specific correction factors are $C_{\mathrm{NGC\,2403}} = 1.153$, $C_{\mathrm{M81}} = 1.096$, $C_{\mathrm{M82}} = 1.005$, and $C_{\mathrm{NGC\,3077}} = 1.083$.
}

\begin{equation}\label{eq:corr}
C = \frac{\int_{0}^{30} 2\pi R \, \Sigma_e \exp \left[ -b_n \left( \left(\frac{R}{R_e}\right)^{1/n} - 1 \right) \right] dR}{
\int_{0}^{3R_{\mathrm{eff}}} 2\pi R \, \Sigma_e \exp \left[ -b_n \left( \left(\frac{R}{R_e}\right)^{1/n} - 1 \right) \right] dR}
\end{equation}

\subsection{{Globular Cluster Luminosity Function}} \label{subsec: gclf}
{The GCLF measures the number density of GCs per magnitude bin, exhibiting a characteristic turnover magnitude (TOM) peak at $M_V \sim -7.5$~\citep{van1985luminosity, rejkuba2012globular, harris2014globular}, and $M_g \sim -7.2$~\citep{jordan2007acs, buzzo2023large}, corresponding to $g \sim 20.3-21.0$. The TOM lies close to the completeness limits of the catalogues (Section~\ref{subsec:comp_cont}), limiting the reliability of the fit and its estimated results to the brightest sources. 
We analyze the GCLF of candidates {estimated by the PCA analysis} within $r   \lesssim 3R_{\mathrm{eff}}$, where clusters are more likely to reside. We limit the analysis to this radial threshold; beyond this distance, the number density of GC candidates flattens while the contribution of contaminants per unit area grows significantly, decreasing the purity of the sample proportionally.
To enhance accuracy, we perform a completeness correction (Section~\ref{subsec:comp_cont}) and estimate the contamination by the fraction of background and foreground sources using the region beyond $r > 20$ arcmin. Although the completeness analysis is conducted in the rSDSS band, we use a correction factor to derive the GCLF in the gSDSS filter.}

\begin{figure}
    \centering
    \includegraphics[width=\linewidth]{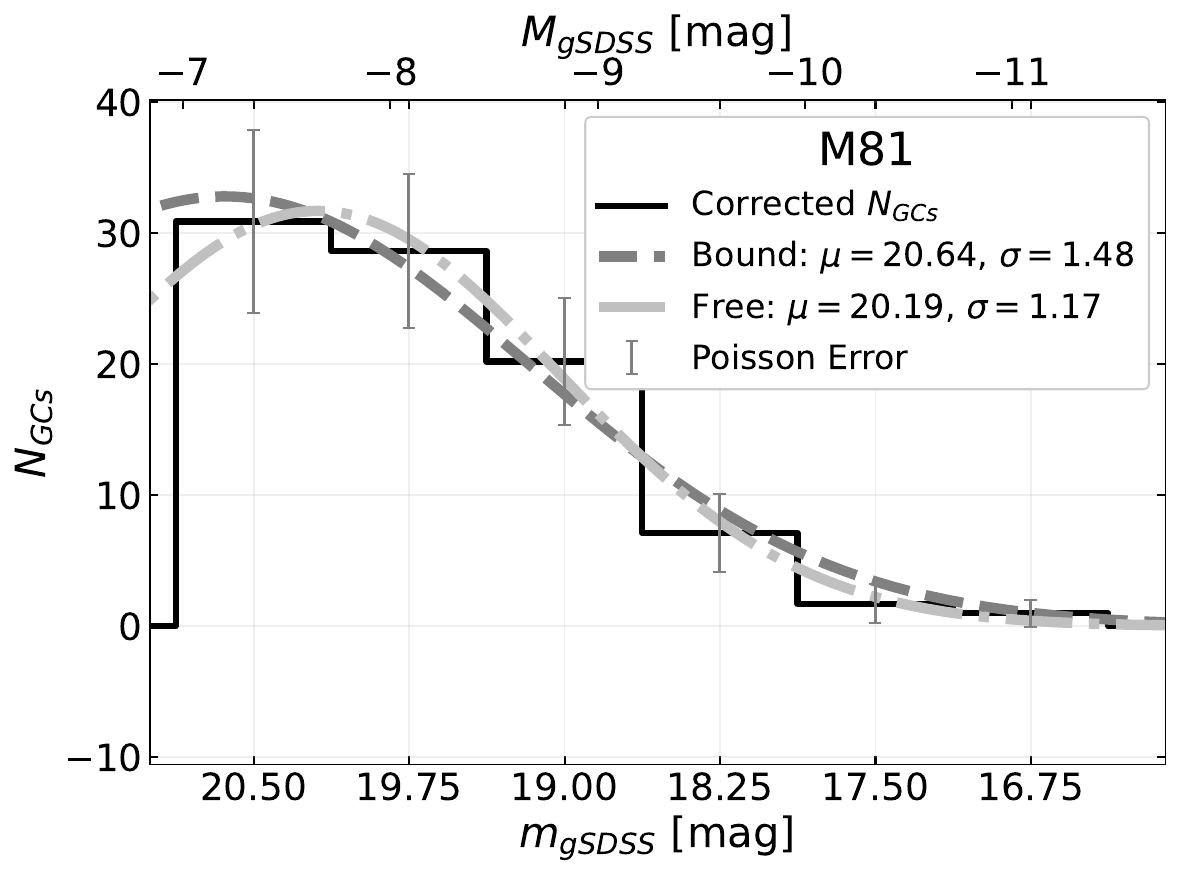}
    \caption{GCLF for M81 selected candidates.}
    \label{fig:gclf}
\end{figure}

{We fit a Gaussian profile to the resulting GCLF to estimate the total number of GC candidates, computed via Equation~\ref{eq:ngc} \citep[adapted from Equation 6 of][]{canossa2024low} using the parameters detailed in Table~\ref{tab:gclf} and Figure~\ref{fig:gclf}, and a standardized bin width of 0.75 mag. Photometric depth constrains the precision of the GCLF fit, as the distribution turnover lies near our completeness-derived magnitude threshold (Section~\ref{subsec:comp_cont}, Figure~\ref{fig:complet}). Consequently, NGC 4236, NGC 4244, and NGC 4449 are excluded from the fit due to low sample size following the completeness and contamination corrections.}

\begin{equation}
    N_{GCs_{\mathrm{GCLF}}} = \frac{A\cdot \sigma_\mathrm{m_{gSDSS}} \cdot \sqrt{2\pi}}{\mathrm{bin \ width}}
    \label{eq:ngc}
\end{equation}

{To compare the robustness of our results, we perform two distinct Gaussian fits, one in which the TOM and dispersion~\citep[$\sigma_\mathrm{m_{gSDSS}}$,][]{blakeslee1997globular} are bounded according to established literature values, and a second unconstrained fit where all parameters are allowed to float freely across our sample. 
This produces two distinct sets of results represented in Table~\ref{tab:gclf}. 
{
NGC 2403 and M81 (Figure~\ref{fig:gclf}) show the largest initial candidate samples from the multivariate analysis. However, the number of candidates for the fitting process in both fields was significantly limited by the radial threshold. Despite this reduction, the candidates beyond the threshold are accounted for in the construction of the correction factor, and both fitting approaches show consistent values for these systems. 
}
Contrarily, M82 and NGC 3077 show the largest discrepancies between bounded and unconstrained fits. These trends indicate that given sufficient statistical sampling, the empirical fits tend to converge to the expected literature parameters. Hereafter, all quoted $N_{\mathrm{GCs}}$ values correspond to those derived from the bounded GCLF fit.}

\begin{deluxetable}{lcccccccccc}
\tablecaption{Globular Cluster Luminosity Function parameters.\label{tab:gclf}}

\tablehead{
\colhead{Galaxy} &
\multicolumn{5}{c}{Bound Fit} &
\multicolumn{5}{c}{Free Fit} \\
\cline{2-6} \cline{7-11}
\colhead{} &
\colhead{$A$} &
\colhead{Mean} &
\colhead{$\sigma_\mathrm{m_{gSDSS}}$} &
\colhead{$N_{\mathrm{GCs_{GCLF}}}$} &
\colhead{TOM} &
\colhead{$A$} &
\colhead{Mean} &
\colhead{$\sigma_\mathrm{m_{gSDSS}}$} &
\colhead{$N_{\mathrm{GCs_{GCLF}}}$} &
\colhead{TOM} \\
\colhead{(1)} &
\colhead{(2)} &
\colhead{(3)} &
\colhead{(4)} &
\colhead{(5)} &
\colhead{(6)} &
\colhead{(7)} &
\colhead{(8)} &
\colhead{(9)} &
\colhead{(10)} &
\colhead{(11)}
}
\startdata
          NGC2403$^*$ & 8.19 & 20.32 & 1.70 & 46 & -7.20 & 8.20 & 20.31 & 1.69 & 46 & -7.21 \\
          M81 & 32.80 & 20.64 & 1.48 & 162 & -7.20 & 31.69 & 20.19 & 1.17 & 124 & -7.65 \\
          M82 & 1.55 & 20.59 & 1.80 & 9 & -7.20 & 1.55 & 19.29 & 1.91 & 10 & -8.49 \\
          NGC3077 & 2.07 & 20.73 & 1.80 & 12 & -7.20 & 3.11 & 19.59 & 0.60 & 6 & -8.34
\enddata
\tablecomments{
Parameters derived from the GCLF fit. Columns (2)--(6) report amplitude, mean (mgSDSS), dispersion ($\sigma_\mathrm{m_{gSDSS}}$), the estimated $N_{\mathrm{GCs_{GCLF}}}$ by Equation \ref{eq:ngc}, and turnover magnitude (TOM, MgSDSS) in the Bound Fit, while Columns (7)--(11) report the corresponding parameters for the Free Fit. $^*$For NGC 2403, candidates from \cite{larsen2025euclid} were also considered.
}

\end{deluxetable}

\subsection{GC Candidate on the NGC 4449 Stellar Stream}
\begin{figure}
    \centering
    \includegraphics[width=\linewidth]{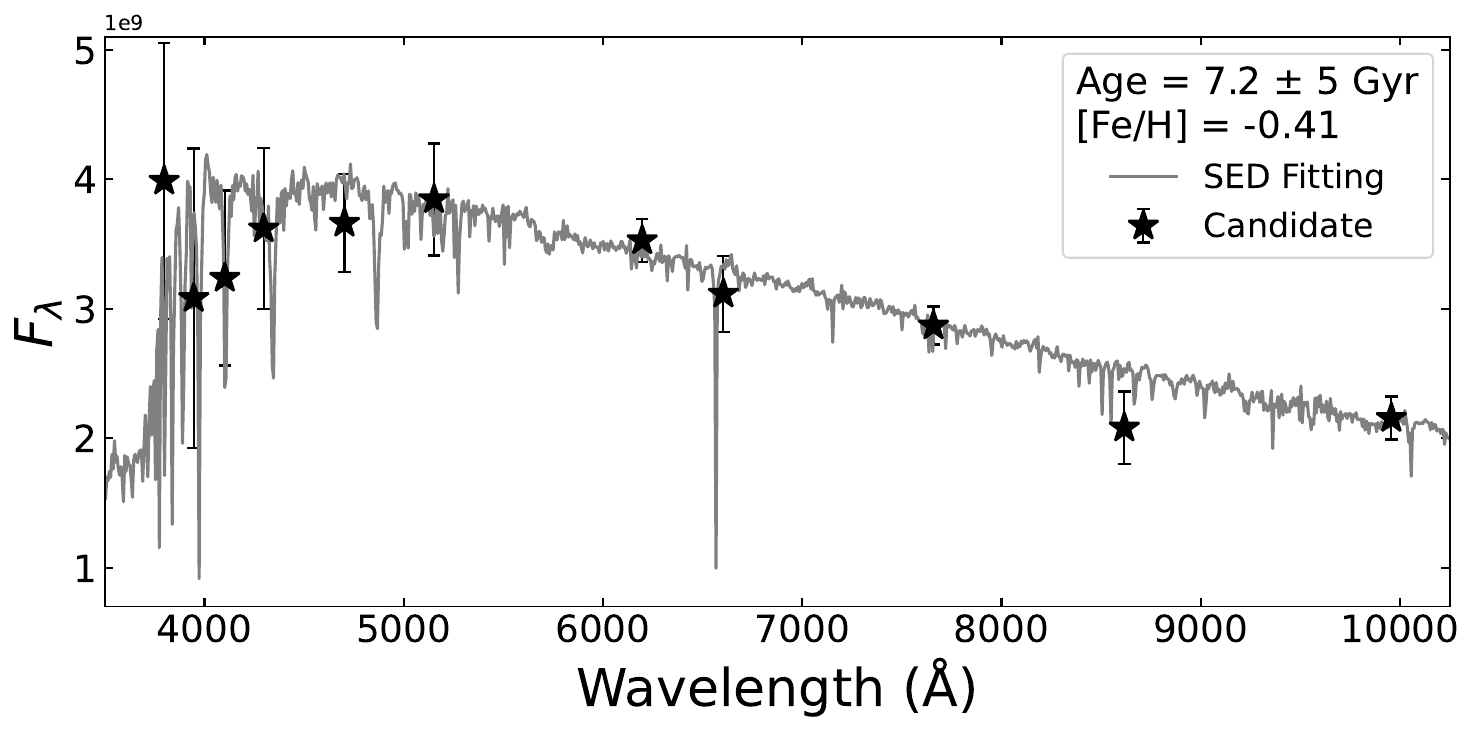}
    \caption{Cigale Spectral Energy Distribution (SED) Fitting of the NGC 4449 GC candidate projected over the tidal stellar stream. More details see \cite{florianoinprep}.}
    \label{fig:stream_cand}
\end{figure}

In this context, a GC candidate (PP1075) located on the outskirts of NGC 4449 is of particular interest (Figure \ref{fig:stream_cand}). Its projected position suggests a possible association either with a faint segment of the known stellar tidal stream, only discernible in stellar density maps of NGC 4449 \citep[see Figure 2 in][]{martinez2012dwarfs} or with a separate low-surface-brightness, shell-like feature on the northwestern side of the galaxy. Where the stellar mass ratio between the two galaxies is $\sim1$:$50$, while the indirectly measured dynamical mass ratio, when including dark matter, may be $\sim1$:$10$-$1$:$5$. Radial velocity measurements are required to confirm this association, which would be crucial not only to establish its likely external origin but also to provide valuable kinematic constraints for improving \textit{N}-body simulations of the interaction between NGC 4449 and its low-mass satellite. 
For an expanded discussion on the estimation of the candidate's age-metallicity relation, see \cite{florianoinprep}.

\section{GC-Galaxy Scaling Relations} \label{sec:disc}
To set this work in a broader context, we compare our results with those of \cite{harris2013catalog}, \cite{harris2015dark}, \cite{dornan2025major}, and \cite{dornan2026globular}, particularly regarding the expected number of GC candidates in our galaxies. 
First, we compare the number of GC candidates with the halo mass of our galaxies and assess whether our results are consistent with this relation.

\begin{figure}
    \centering
    \includegraphics[width=\linewidth]{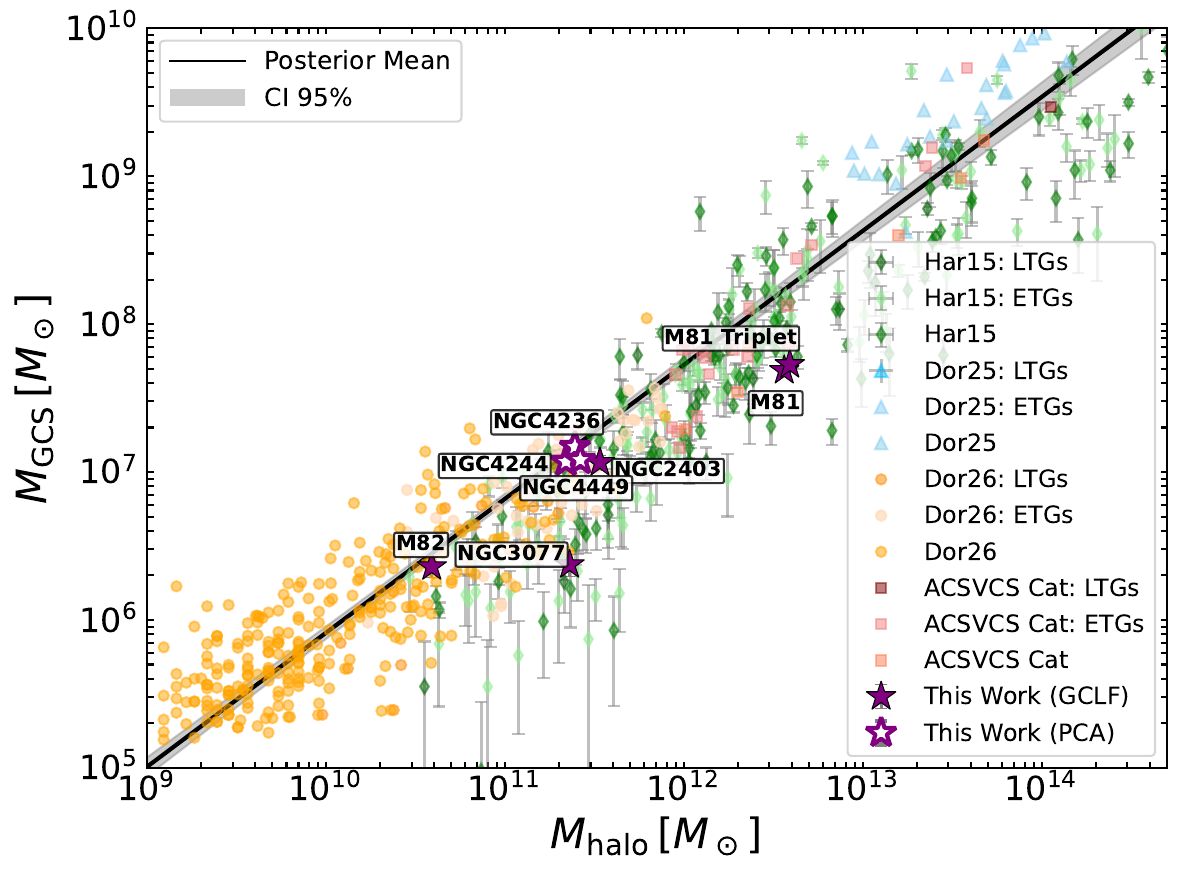}
    \caption{Relation of each galaxy halo mass with the estimated total mass of the globular cluster system. Har15:  \cite{harris2015dark}, Dor25: \cite{dornan2025major}, and Dor26: \cite{dornan2026globular}.}
    \label{fig:halo_mass}
\end{figure}

To further investigate the galaxies' GCS, we estimate the total GC mass in each galaxy. 
The GCS mass is estimated as $M_{\mathrm{GCs}} = N_{\mathrm{GCs}} \times \langle M_{\mathrm{GC}} \rangle$, where the mean GC mass is derived from its relation with the galaxy dynamical mass \citep{harris2013catalog}. The mean GC mass is $ \langle M_{\mathrm{GC}} \rangle = (2.26 \ \cdot \ 10^4) M_{\mathrm{dyn}}^{0.098}$ and the dynamical mass is defined as $M_{\mathrm{dyn}} = 4 \sigma_{e}^{2} R_{\mathrm{eff}} / G$, velocity dispersions ($\sigma_{e}$) were obtained from \cite{ho2009search}.

We adopt the \cite{hudson2014dark} stellar-to-halo mass relations to estimate the galaxies' halo masses in the ACS Virgo Cluster Survey and for those analyzed in \cite{dornan2026globular}. Although more recent data from the Next Generation Virgo Cluster Survey (NGVS) are available, we use the ACS Virgo Cluster Survey due to its public availability and accessibility.

In Figure \ref{fig:halo_mass}, we describe the behavior of the expected {total mass of the GC systems} (Table \ref{tab:summary}) as a function of the halo mass of the sample galaxies (Table \ref{tab:galaxies_prop}), with other galaxies present in previous studies. To assess their relationship, we use Bayesian statistics to obtain the best-fitting model. With the equation in Figure \ref{fig:halo_mass} being described as $\log_{10} M_{\rm GCS} = (-3.14^{+0.17}_{-0.14}) + (0.905^{+0.014}_{-0.014}) \cdot \log_{10} M_{\rm halo}$. The resulting values for the total GC mass, with their respective error, are summarized in Table \ref{tab:summary}. A more direct comparison of the mass-GC correlation is seen in Figure \ref{fig:halo_mass_vs_ngcs}, where we correlate the number of GCs obtained with the galaxies' halo mass.

\begin{figure}
    \centering
    \includegraphics[width=\linewidth]{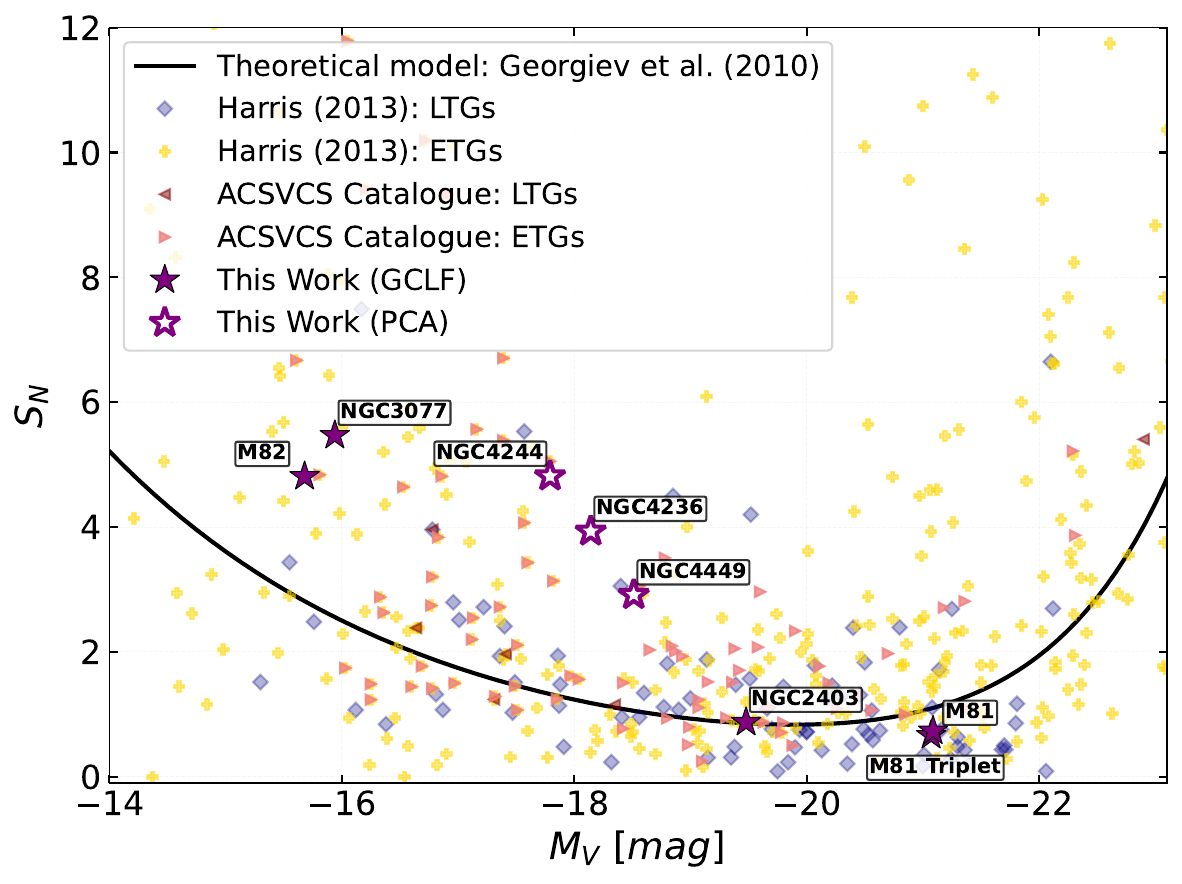}
    \caption{Estimation of the specific frequency ($S_N$) of GC for the sample galaxies. The fit is based on \cite{georgiev2010globular}.}
    \label{fig:spec_freq}
\end{figure}

In Figure \ref{fig:spec_freq}, we estimate the specific frequency ($S_N$) of GCs in each of our galaxies, a property described by $S_N = N_\mathrm{GCs} \cdot 10^{0.4(M_V+15)}$~\citep{harris1981globular}. The $S_N$ correlates the number of GCs with the V-band absolute magnitude of a given galaxy (see Table \ref{tab:galaxies_prop} for the V-band apparent magnitude). The fit, based on Equation 23 of \cite{georgiev2010globular}, traces the best-fitting curve for the selected sample. 
See Table \ref{tab:summary} for each galaxy's $S_N$.

\begin{deluxetable}{lccc}
\tablecaption{Summary of GC system properties for the galaxies in the sample.\label{tab:summary}}
\tablehead{
\colhead{\shortstack{Galaxy \\ (1)}} &
\colhead{\shortstack{$N_\mathrm{GCs}$ \\ (2)}} &
\colhead{\shortstack{$M_\mathrm{{GCSs}} \ [10^6 \ M_\odot] $ \\ (3)}} &
\colhead{\shortstack{{$S_N$} \\ (4)}} 
}
\startdata
NGC2403$^\dagger$        & 54 & $11.59 \pm 1.28$ & 0.87 \\
NGC4236$^*$              & 71 & $14.81 \pm 1.37$ & 3.93 \\
NGC4244$^*$              & 63 & $11.76 \pm 0.76$ & 4.81 \\
NGC4449$^*$              & 74 & $12.07 \pm 1.37$ & 2.91 \\
M81$^\dagger$            & 178 & $48.60 \pm 0.46$ & 0.66 \\
M82$^\dagger$            & 9 & $2.29 \pm 0.35$ & 4.81 \\
NGC3077$^\dagger$        & 13 & $2.37 \pm 0.40$ & 5.47 \\
M81 Triplet$^\dagger$    & 200 & $53.25 \pm 1.21$ & 0.73
\enddata
\tablecomments{
    (2) Number of estimated GC candidates.
    (3) Integrated mass of the GCSs, $M_{\mathrm{GCSs}}$. (4) Specific frequency, $S_N$. $\dagger$ refers to the $N_{GCs}$ derived from the GCLF fitting {which were corrected by their radial density profile of the candidates}. $*$ represents {a general estimate of the} number of candidates directly from the Multivariate Analysis with PCA, {within the entire J-PLUS field}. The M81 Triplet product is considered by the combined properties of the three individual galaxies. 
}
\end{deluxetable}

\section{Summary and Conclusions} \label{sec:summary}
In this work, we study a set of seven galaxies: NGC 2403, NGC 4244, NGC 4449, NGC 4236, and the M81 Triplet (M81/M82/NGC 3077), starting from the development of a methodology to create Multi-band photometric catalogues and, with them, continuing to build a globular cluster candidate selection technique. The relevant achievements are summarized as: 
\begin{itemize}
    \item Using a custom \texttt{SExtractor} pipeline, we recover sources in regions within three times the $R_\mathrm{eff}$ of the sample galaxies, achieving a mean global completeness of 90\% at $\mathrm{Mag_{rSDSS} \sim 20.46}$;
    \item Using a PCA projection of the color space, and adopting 100 spectroscopically confirmed GCs as a reference population, we identify 1,141 GC candidates across the sample.
    \item 
    We benchmark our methodology through the visual inspection of promising candidates with high-resolution imaging from Euclid and JWST;
    \item The Multivariate Analysis shows preference for redder (gSDSS - iSDSS $>$ 0.5) objects, consistent with the expected color for old-GCSs;
    \item  The radial density profiles of the selected candidates show an over-concentration near their host galaxies, declining at larger radii;
    \item The estimated GC populations and scaling relations are broadly consistent with previous studies of nearby galaxies, reinforcing the empirical connection between halo mass and GC system mass;
    \item The candidates could be further studied in \cite{florianoinprep} using SED Fitting with CIGALE, to better understand the relations of age and metallicity of the selected candidates;
    \item Although this work exploits the full J-PLUS filter set through a PCA-based approach, the methodology itself is not filter-dependent, as it relies on identifying the principal components that best separate GCs from contaminants. An analogous procedure can be applied to LSST-like datasets using their broad-band filters. While the smaller number of filters may reduce the discriminating power, the main color information is preserved, particularly when complemented by near-infrared data (e.g., $Y_E$ band), building a homogeneous GC catalogue across the nearby universe.
\end{itemize}

Overall, this study demonstrates that multi-band photometric surveys combined with statistical techniques provide a framework for identifying GCSs in late-type galaxies, opening new ways for exploring galaxy assembly histories in the local Universe.
Future spectroscopic follow-up will be essential for quantitative assessment of the efficiency and contamination rate of the selection method and to derive precise ages and metallicities.

\begin{acknowledgments}
{
We thank the referee for reading the manuscript and for their mindful and constructive report, which helped us to improve the final version of the paper.}
We thank Veronica Dornan and Bill Harris for sharing their catalogues.
PSL acknowledges Fabricio Ferrari and Teymoor Saifollahi for helpful comments during the early stages of this work, during their undergraduate thesis project.
ACS acknowledges support from FAPERGS (grants 23/2551-0001832-2 and 24/2551-0001548-5), CNPq (grants 314301/2021-6, 312940/2025-4, 445231/2024-6, and 404233/2024-4), and CAPES (grant 88881.004428/2024-01, and Proj. 0001).
PSL research is supported by a M.Sc. student’s CNPq grant (130282/2026-0). 
LAG-S acknowledges financial support from CAPES through the CAPES/AUGM Program 88881.004428/2024-01. LLN acknowledges the CNPq grant 151798/2025-7.

Based on observations made with the JAST80 telescope and T80Cam camera for the J-PLUS project at the Observatorio Astrof\'{\i}sico de Javalambre (OAJ), in Teruel, owned, managed, and operated by the Centro de Estudios de F\'{\i}sica del  Cosmos de Arag\'on (CEFCA). We acknowledge the OAJ Data Processing and Archiving Unit (UPAD; \citealt{upad}) for reducing the OAJ data used in this work.
Funding for the J-PLUS Project has been provided by the Governments of Spain and Arag\'on through the Fondo de Inversiones de Teruel; the Aragonese Government through the Research Groups E96, E103, E16\_17R, E16\_20R, and E16\_23R;  grants PID2024-162229NB-I00, PID2024-155572NB-C21, and PID2024-155572NB-C22 (MICIU/AEI/10.13039/501100011033 and ERDF/EU); the Spanish Ministry of Science and Innovation (MCIN/AEI/10.13039/501100011033 y FEDER, Una manera de hacer Europa) with grants PID2021-124918NB-C41, PID2021-124918NB-C42, PID2021-124918NA-C43, and PID2021-124918NB-C44; the Spanish Ministry of Science, Innovation and Universities (MCIU/AEI/FEDER, UE) with grants PGC2018-097585-B-C21 and PGC2018-097585-B-C22; the Spanish Ministry of Economy and Competitiveness (MINECO) under AYA2015-66211-C2-1-P, AYA2015-66211-C2-2, AYA2012-30789, and ICTS-2009-14; and European FEDER funding (FCDD10-4E-867, FCDD13-4E-2685). The Brazilian agencies FINEP, FAPESP, and the National Observatory of Brazil have also contributed to this project.

This research has made use of the NASA/IPAC Infrared Science Archive, which is funded by the National Aeronautics and Space Administration and operated by the California Institute of Technology.

{The authors used generative AI assistants for language editing and programming support. The authors take full responsibility for the content of this work, as a result of their own scientific ideas, analyses, interpretations, and conclusions.}
\end{acknowledgments}

\begin{contribution}
Conceptualization: ACS, JPC, CB, RSS; methodology: RSS, ACS, NSS; data curation, PSL; software: PSL, JPC, NSS, RSS; formal analysis: PSL; visualization, PSL, TP, GBK; resources, ACS, CB; supervision: ACS, JPC, CB, TP, RSS; writing-draft preparation: PSL; writing-review and editing: PSL, ACS, JPC, CB, PF, NSS, TP, RSS, NP, PC, LAG-S, GKB, DMD, MCG, EMP, NLKM, EDS, YJT, LLN, AAC; project administration: ACS, JPC, CB, PSL; funding acquisition: ACS, JPC, CB. data-development: CLS, HVR, AJC, AMF, RA, AE, DCH, RD, CHM, MM, LS, JV.

\end{contribution}

\section*{Data Availability}
The catalogue will be made available in CDS’s VizieR. 

\facilities{Euclid, GAIA, IRSA (10.26131/IRSA537), J-PLUS, JSWT.}

\software{ArviZ~\citep{martin2026arviz},
astropy~\citep{robitaille2013astropy},
Matplotlib~\citep{Hunter2007},
MissForest~\citep{stekhoven2012missforest},
NumPy~\citep{harris2020array},
Pandas~\citep{reback2020pandas},
PCA~\citep{pearson1901liii, jolliffe2016principal},
PyMC~\citep{abril2023pymc},
SciPy~\citep{virtanen2020scipy},
SExtractor~\citep{bertin1996sextractor},
UMAP~\citep{mcinnes2018umap},
XGBoost~\citep{chen2015xgboost}.}

%



\appendix

\section{Appendix information}
\subsection{Resulting Catalogue}

\begin{deluxetable*}{cccccccccccc}
\tablecaption{Final catalogue of GC candidates.\label{tab:cat_preview}}
\tablehead{
\colhead{\shortstack{ID \\ (1)}} &
\colhead{\shortstack{RA \\ (2)}} &
\colhead{\shortstack{Dec \\ (3)}} &
\colhead{\shortstack{$g$ \\ (4)}} &
\colhead{\shortstack{$r$ \\ (5)}} &
\colhead{\shortstack{$i$ \\ (6)}} &
\colhead{\shortstack{FWHM \\ (7)}} &
\colhead{\shortstack{CS \\ (8)}} &
\colhead{\shortstack{pm \\ (9)}} &
\colhead{\shortstack{E(B-V) \\ (10)}} &
\colhead{\shortstack{PC1 \\ (11)}} &
\colhead{\shortstack{PC2 \\ (12)}}
}
\startdata
PP1 & 149.48 & 68.82 & $19.99 \pm 0.07$ & $19.41 \pm 0.04$ & $19.19 \pm 0.04$ & 2.30 & 1.00 & 99.00 & 0.07 & -2.92 & 0.41 \\
PP2 & 149.54 & 68.81 & $20.18 \pm 0.09$ & $19.48 \pm 0.04$ & $19.33 \pm 0.04$ & 2.83 & 0.96 & $1.28 \pm 1.60$ & 0.08 & -0.73 & 0.68 \\
PP3 & 150.10 & 68.93 & $18.81 \pm 0.03$ & $18.29 \pm 0.02$ & $18.15 \pm 0.02$ & 2.49 & 0.98 & $2.76 \pm 0.12$ & 0.08 & -2.66 & 1.91 \\
PP4 & 150.25 & 68.88 & $18.17 \pm 0.02$ & $17.46 \pm 0.01$ & $17.19 \pm 0.01$ & 2.00 & 0.99 & $1.16 \pm 0.08$ & 0.08 & 1.12 & 2.19 \\
PP5 & 150.29 & 68.89 & $19.84 \pm 0.06$ & $19.27 \pm 0.03$ & $19.15 \pm 0.04$ & 1.97 & 0.98 & $2.46 \pm 0.23$ & 0.08 & -2.13 & 2.56 \\
\vdots & \vdots & \vdots & \vdots & \vdots & \vdots & \vdots & \vdots & \vdots & \vdots & \vdots & \vdots \\
PP1139 & 186.47 & 44.12 & $20.45 \pm 0.12$ & $19.82 \pm 0.05$ & $19.44 \pm 0.05$ & 3.38 & 0.97 & 99.00 & 0.01 & -1.37 & -1.02 \\
PP1140 & 186.95 & 44.20 & $20.60 \pm 0.14$ & $20.02 \pm 0.06$ & $19.74 \pm 0.07$ & 3.66 & 0.94 & 99.00 & 0.02 & -3.54 & 1.27 \\
PP1141 & 186.21 & 44.42 & $20.62 \pm 0.14$ & $20.21 \pm 0.07$ & $19.84 \pm 0.07$ & 3.92 & 0.94 & 99.00 & 0.01 & -1.82 & 1.23 \\
\enddata
\tablecomments{
(1) Unique identifier assigned to each GC candidate.
(2) and (3) Right Ascension and Declination of the candidate, in degrees.
(4)--(6) $g$, $r$, and $i$-band apparent magnitudes and their uncertainties.
(7) Full Width at Half Maximum (FWHM) of the candidate, in pixels. {The publicly available catalogue will provide the 12 filters and their respective errors}.
(8) CLASS\_STAR, which quantifies the likelihood that the source is point-like, with values approaching 1 indicating more point-like sources.
(9) GAIA proper motion, in mas/yr, with its associated uncertainty. A value of 99.00 indicates that no proper motion measurement was available.
(10) Galactic foreground extinction, E(B-V), from \cite{schlegel1998maps}.
(11) and (12) Coordinates along the first and second principal components (PC1 and PC2), respectively, used in the PC projection for candidate selection.
Table \ref{tab:cat_preview} is published in its entirety in the electronic 
edition of the {\it Astrophysical Journal}.  A portion is shown here 
for guidance regarding its form and content.}
\end{deluxetable*}

\subsection{Complementary Information} \label{sec:more_info} 

\begin{deluxetable}{lcc}[h]
\tablecaption{Number of selected GC candidates in each galaxy.\label{tab:number_of_cand_pca}}
\tablehead{
\colhead{\shortstack{Galaxy \\ (1)}} &
\colhead{\shortstack{\# of Candidates \\ (2)}} &
\colhead{\shortstack{\% of the original sample \\ (3)}}
}
\startdata
         NGC 2403 & 584 & 0.86 \\
         NGC 4236 & 71 & 0.35 \\
         NGC 4244 & 63 & 0.31 \\
         NGC 4449 & 74 & 0.42 \\
         M81 Triplet & 349 & 0.66 \\
\enddata
\tablecomments{(2) Number of candidates identified through the Multivariate selection. This value is subject to contamination and incompleteness. (3) Percentage that the candidates represent of the original sample.}
\end{deluxetable}

\subsection{Complementary Analysis} \label{sec:more_analysis}

\begin{figure*}
    \centering
    \includegraphics[width=0.9\linewidth]{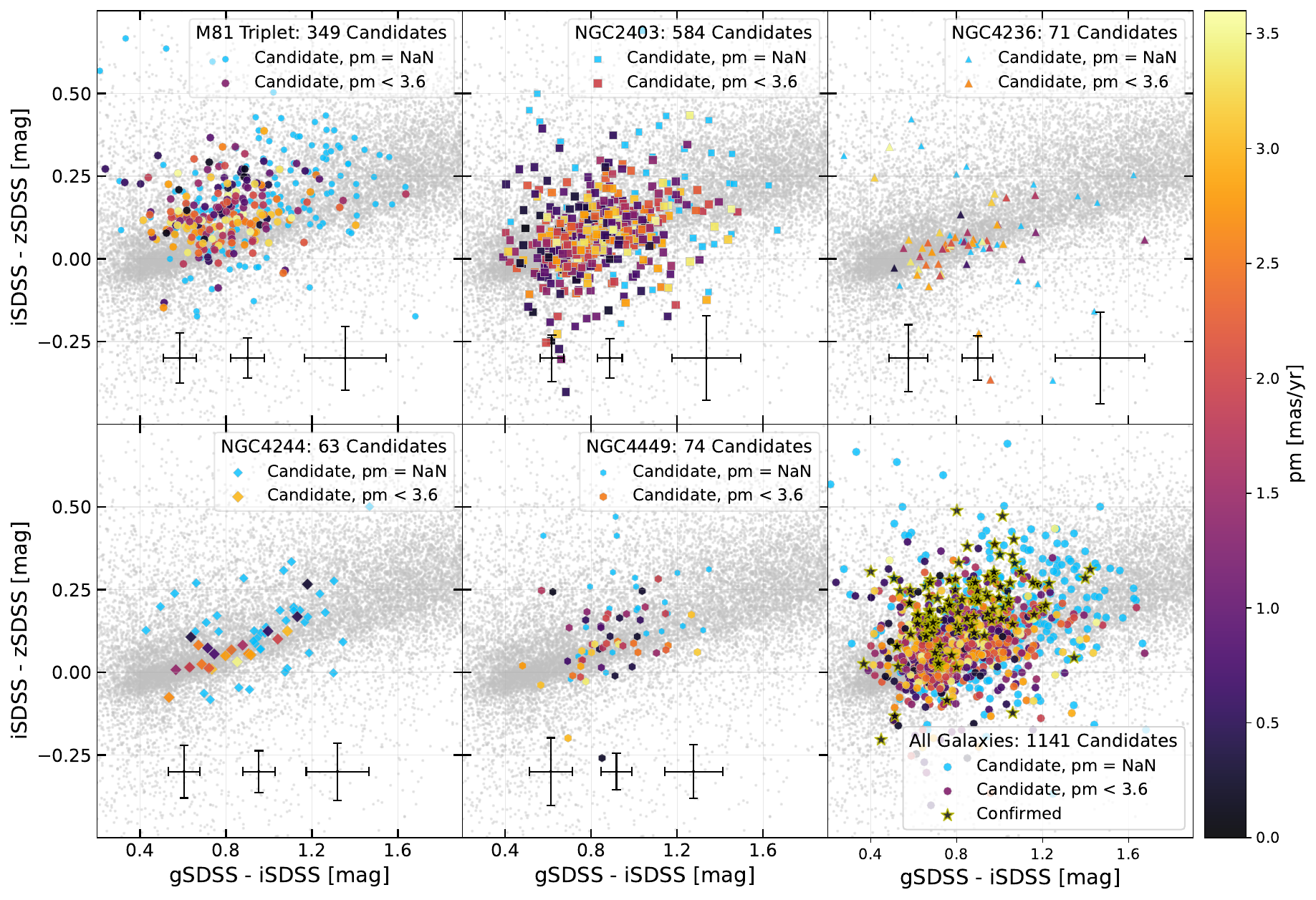}
    \caption{Color-color diagrams of the complete analyzed sample, the selected GC candidates, and the spectroscopically confirmed GCs, according to the legend, displayed for the galaxies M81 Triplet, NGC 2403, NGC 4236, NGC 4244, and NGC 4449. The color scale indicates the measure of proper motion of the candidates.}
    \label{fig:g-ixi-z_mosaic}
\end{figure*}

The candidate sample represented by a different color set, visualized in the color-color diagrams in Figure \ref{fig:g-ixi-z_mosaic}. This figure displays the identified candidates alongside the established spectroscopic sample for comparison.

\begin{figure}
    \centering
    \includegraphics[width=\linewidth]{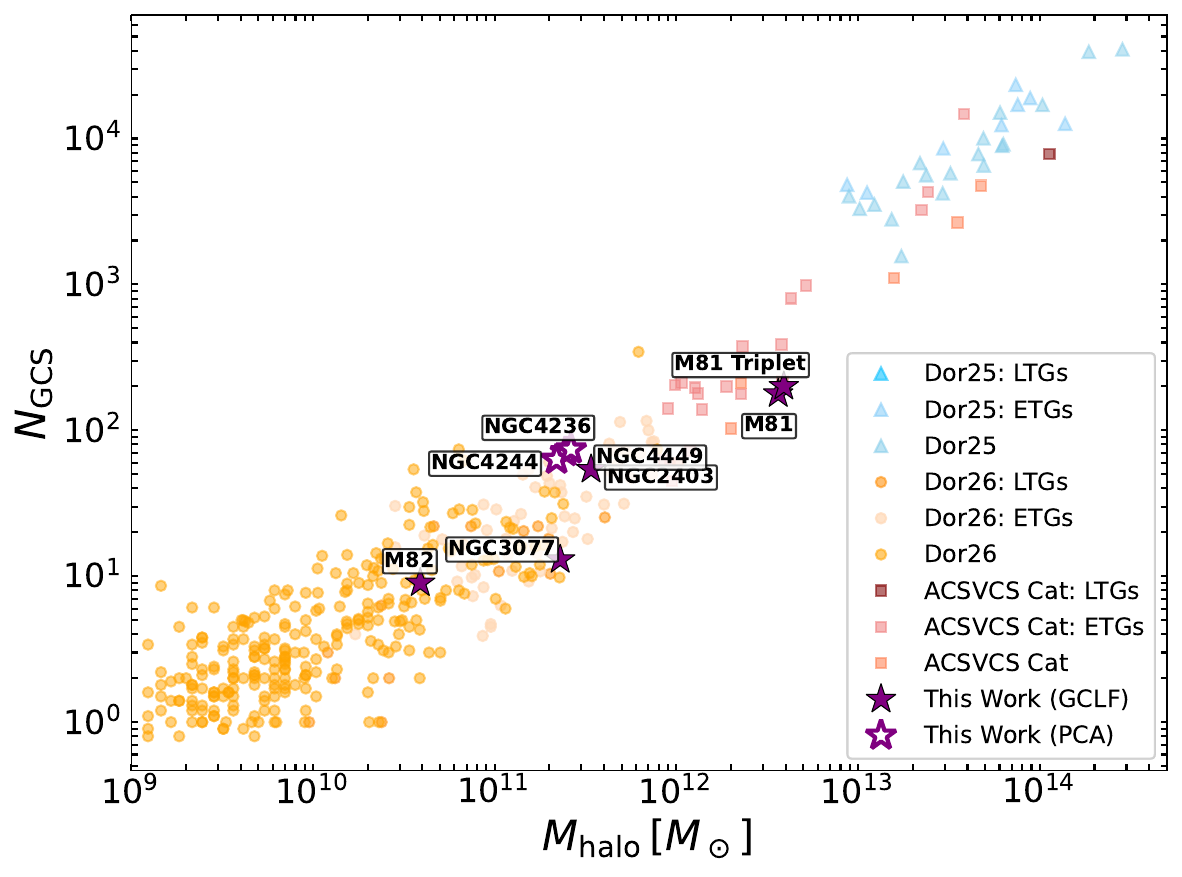}
    \caption{Estimation of the number of GCS in the sample galaxies compared to the halo mass of their host galaxy.}
    \label{fig:halo_mass_vs_ngcs}
\end{figure}

Direct comparison between host galaxy halo masses and the number of GC candidates, accounting for their uncertainties. To reinforce the statistical significance of the correlation, supplementary catalogs were integrated into the dataset (Figure \ref{fig:halo_mass_vs_ngcs}).

\subsection{Initial Metallicity Analysis} \label{subsec:metal}
\begin{figure}
    \centering
    \includegraphics[width=\linewidth]{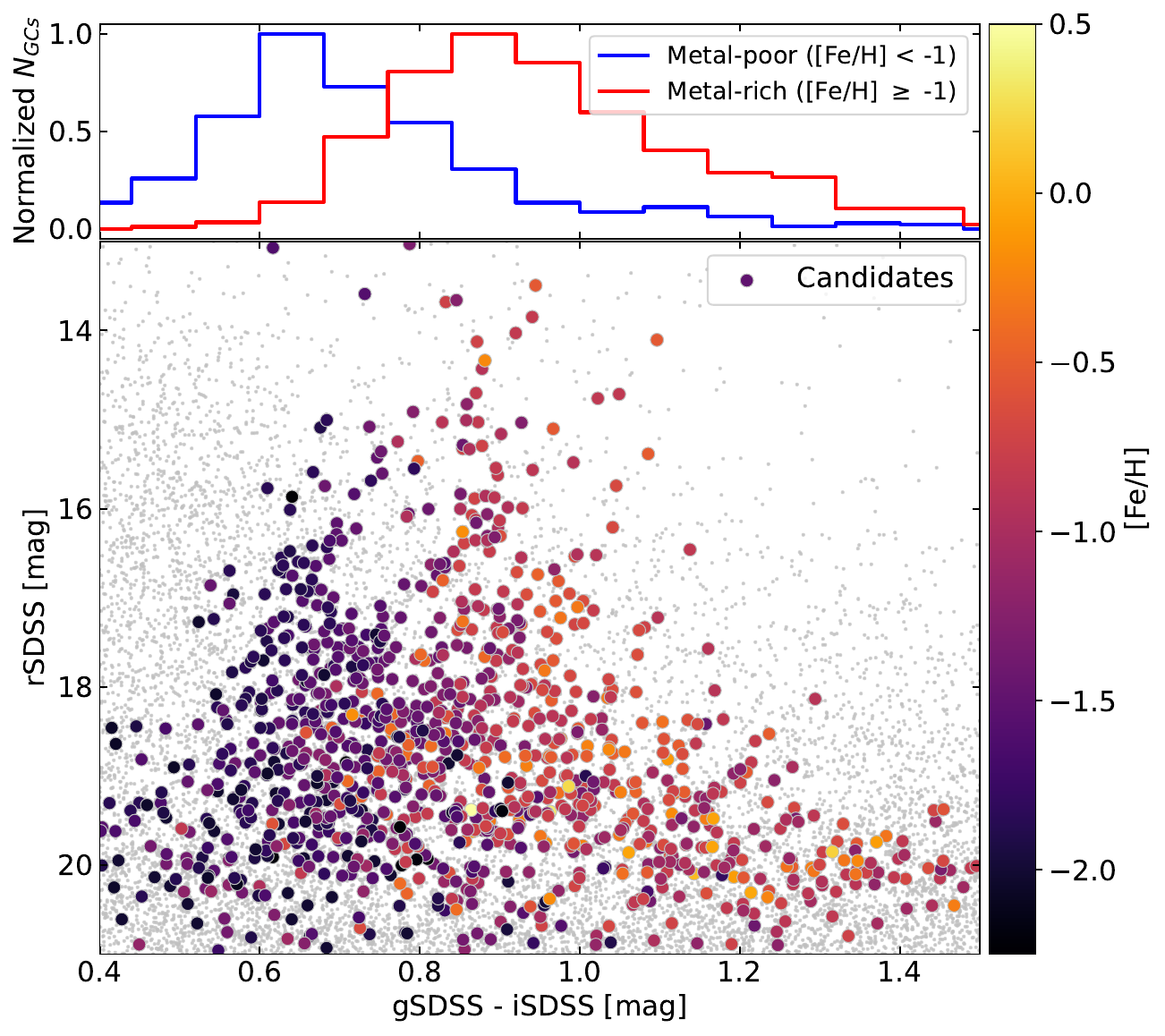}
    \caption{Color-Magnitude Diagram of the selected candidates, with initial estimation of metallicity by XGBoost.}
    \label{fig:metal}
\end{figure}

To study the metallicity of the selected candidates, we follow the work of \cite{chies2022j}, where the candidates' [Fe/H] is estimated using XGBoost~\citep{chen2015xgboost}, a scalable regression-tree-based model. XGBoost uses the spectroscopic metallicity values of confirmed GCs from \cite{nantais2010spectroscopy} to initialize its supervised learning algorithm, and is able to estimate the metallicity of the candidates, based on the correlation, in the PC1 and PC2 spaces, between the confirmed objects and the candidates obtained through Multivariate Analysis.
From Figure \ref{fig:metal}, we observe that the metallicity-color correlation, where bluer GCs are more metal-poor, whereas the redder GCs tend to have higher metallicities. It is a noticeable hint of a GC bimodality, with a metal-poor peak and a metal-rich sequence. 

Further discussion on metallicity can be seen in \cite{florianoinprep}, where the age-metallicity of the candidates is explored via SED Fitting.

\subsection{Non-Linear Projection Method}
As a secondary tool, we use Uniform Manifold Approximation and Projection (UMAP) for Multivariate Analysis; unlike PCA, UMAP explores non-linear correlations. For comparison, we use the same initial sample as the one used in the PCA analysis, using the same nine dimensions for selection. 

\begin{figure}
    \centering
    \includegraphics[width=\linewidth]{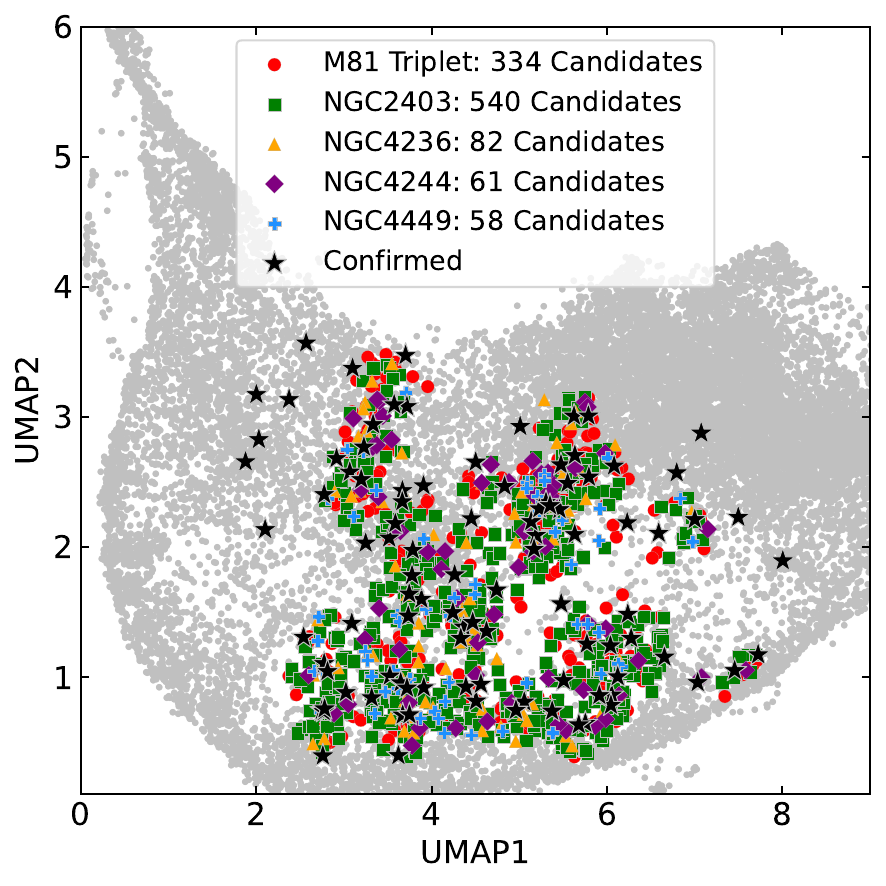}
    \caption{UMAP projection of a new run of candidates.}
    \label{fig:umap}
\end{figure}

\begin{figure}
    \centering
    \includegraphics[width=\linewidth]{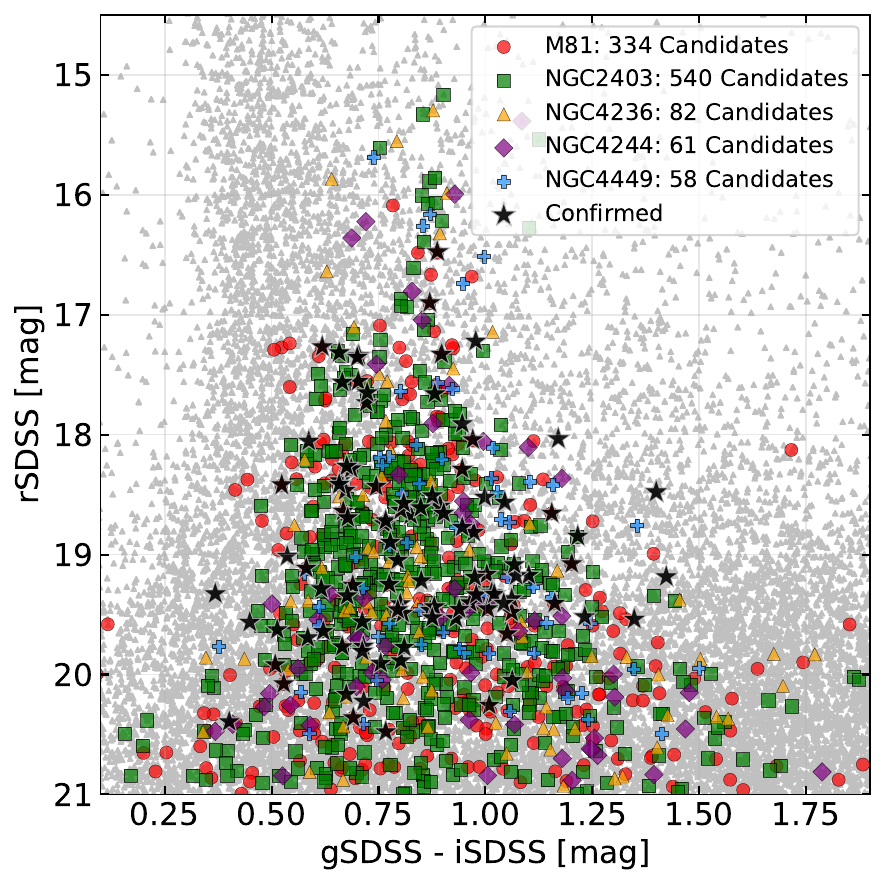}
    \caption{Color-Magnitude Diagram of the Multivariate Analysis of the candidates using UMAP.}
    \label{fig:umap_gi}
\end{figure}

From Figures \ref{fig:umap} and \ref{fig:umap_gi}, we observe the results of this analysis. On the left panel, we observe the UMAP1 vs. UMAP2 projection and see the clustering patterns of the selected objects. On the bottom panel, we can observe a CMD of the selected candidates, and see that the number and shape of both the PCA (Figure \ref{fig:g-ixr_mosaic}) and the UMAP selected candidates are similar, with the UMAP selection having fewer objects in regions of rSDSS $<$ 16, when compared to the PCA. The similarities might indicate that GC color correlations may be limited to linear relations \citep{schweder2026contribution}.

\bibliography{sample7}{}

\bibliographystyle{aasjournalv7}

\input{affiliations}




\end{document}

%% file: affiliations.tex
\footnotesize
\textsuperscript{1}{Departamento de Astronomia, Instituto de Física, Universidade Federal do Rio Grande do Sul, Porto Alegre, RS 90040-060, Brazil}

\textsuperscript{2}{Facultad de Ciencias Astronómicas y Geofísicas de la Universidad Nacional de La Plata, and Instituto de Astrofísica de La Plata, Paseo del Bosque S/N,B1900FWA La Plata, Argentina}

\textsuperscript{3}{Consejo Nacional de Investigaciones Científicas y Técnicas, Godoy Cruz 2290, C1425FQB, Ciudad Autónoma de Buenos Aires, Argentina}

\textsuperscript{4}{Departamento Acadêmico de Física, Universidade Tecnológica Federal do Paraná, Av. Sete de Setembro 3165, Curitiba, Brazil}

\textsuperscript{5}{Observatoire astronomique de Strasbourg, Université de Strasbourg, 11 rue de l'Université, 67000 Strasbourg, France}

\textsuperscript{6}{Centre for Astrophysics Research, University of Hertfordshire, College Lane, Hatfield, AL10 9AB, UK}

\textsuperscript{7}{Department of Physics \& Astronomy, University of North Carolina at Chapel Hill, NC 27599-3255, USA}

\textsuperscript{8}{Universidade de São Paulo, Instituto de Astronomia, Geofísica e Ciências Atmosféricas, 05508-090 São Paulo, Brazil}

\textsuperscript{9}{Centro de Estudios de Física del Cosmos de Aragón (CEFCA), 1 Plaza San Juan, 44001 Teruel, Spain}

\textsuperscript{10}{ARAID Foundation, Avda. de Ranillas, 1D, E-50018 Zaragoza,
Spain}

\textsuperscript{11}{Unidad Asociada CEFCA–IAA, CEFCA, Unidad Asociada al CSIC por el IAA y el IFCA, Plaza San Juan 1, 44001 Teruel, Spain}

\textsuperscript{12}{Kapteyn Astronomical Institute, University of Groningen, Landleven 12, NL-9747 AD Groningen, the Netherlands}

\textsuperscript{13}{Instituto de Astrofísica de Andalucía (IAA-CSIC), Glorieta de la Astronomía s/n, 18008 Granada, Spain}

\textsuperscript{14}{Valongo Observatory, Federal University of Rio de Janeiro, Ladeira Pedro Antonio 43, Saude Rio de Janeiro, RJ, 20080-090, Brazil}

\textsuperscript{15}{Donostia International Physics Centre (DIPC), Paseo Manuel de Lardizabal 4, 20018 Donostia-San Sebastián, Spain}

\textsuperscript{16}{IKERBASQUE, Basque Foundation for Science, 48013, Bilbao, Spain}

\textsuperscript{17}{Observatório Nacional - MCTI (ON), Rua Gal. José Cristino 77, São Cristóvão, 20921-400 Rio de Janeiro, Brazil}

\textsuperscript{18}{University of Michigan, Department of Astronomy, 1085 South University Ave., Ann Arbor, MI 48109, USA}

\textsuperscript{19}{University of Alabama, Department of Physics and Astronomy, Gallalee Hall, Tuscaloosa, AL 35401, USA}

\textsuperscript{20}{Instituto de Astrofísica de Canarias, La Laguna, 38205, Tenerife, Spain}

\textsuperscript{21}{Departamento de Astrofísica, Universidad de La Laguna, 38206, Tenerife, Spain}
